\documentclass[11pt, notitlepage,aps,preprintnumbers,superscriptaddress,nofootinbib,aps,prd,floatfix]{revtex4-2}
\pdfoutput=1
\usepackage{graphicx}
\usepackage{dcolumn}
\usepackage{array}
\usepackage{bm}
\usepackage{slashed}
\usepackage{physics}
\usepackage{extarrows}
\usepackage{multirow,array}
\usepackage{amsmath,amssymb,physics}
\usepackage{subfigure}
\usepackage{enumitem}
\setlist{nolistsep}
\usepackage{xcolor}
\usepackage{url}
\usepackage{slashed}
\usepackage{hyperref}
\usepackage{orcidlink}
\definecolor{nicered}{rgb}{0.5,0.,0.}
\definecolor{nicegreen}{rgb}{0.,0.5,0.}
\definecolor{niceblue}{rgb}{0.,0.,0.5}
\hypersetup{colorlinks,citecolor=nicegreen,linkcolor=nicered,urlcolor=niceblue}

\usepackage{braket}
\usepackage{colortbl}
\usepackage{gensymb}
\usepackage{comment}
\usepackage{enumitem}
\setlist{nolistsep}
\usepackage{setspace}
\usepackage[capitalise]{cleveref}

\usepackage{wasysym} 
\usepackage{adjustbox}

\newcommand{\GeV}{\textrm{GeV}}
\newcommand{\TeV}{\textrm{TeV}}
\newcommand{\MeV}{\textrm{MeV}}
\newcommand{\nm}{\textrm{nm}}

\newcommand{\calL}{\mathcal{L}}
\newcommand{\calM}{\mathcal{M}}

\newcommand{\el}{\textrm{el}}

\newcommand{\ifb}{\textrm{fb}^{-1}}

\begin{document}

\author{Monica Leys\orcidlink{0009-0000-8694-2872}}
\email{mleys@washjeff.edu}
\affiliation{Department of Physics, Washington \& Jefferson College, Washington, PA 15301, USA\looseness=-1}
\affiliation{Pittsburgh Particle Physics, Astrophysics, and Cosmology Center, Department of Physics and Astronomy, University of Pittsburgh, Pittsburgh, PA 15260, USA\looseness=-1}

\author{Keping Xie\orcidlink{0000-0003-4261-3393}}
\email{kepingxie@sjtu.edu.cn}
\affiliation{State Key Laboratory of Dark Matter Physics \& Key Laboratory for Particle Astrophysics and Cosmology (MOE) \& Shanghai Key Laboratory for Particle Physics and Cosmology, Tsung-Dao Lee Institute \& School of Physics and Astronomy, Shanghai Jiao Tong University, Shanghai 201210, China\looseness=-1}
\affiliation{Department of Physics and Astronomy, Michigan State University, East Lansing, MI 48824, USA}

\preprint{MSUHEP-25-005}

\title{Promptly decaying photon-coupled axion-like particles at the Electron-Ion Collider}

\begin{abstract}
We investigate the prospects for searching for axion-like particles (ALPs) coupled to photons at the Electron-Ion Collider (EIC) to be built at Brookhaven National Laboratory, in both electron--proton and electron--ion collisions. We pursue two complementary strategies. The first exploits coherent electron--ion and elastic electron--proton scattering, in which the beam ion or proton remains intact and the diphoton resonance is accompanied by little hadronic activity at the primary vertex; the coherent nuclear channel further benefits from the $Z^2$ enhancement of the nuclear photon flux. We simulate the irreducible light-by-light and double bremsstrahlung backgrounds and develop a boosted decision tree analysis that suppresses the double bremsstrahlung background by up to three orders of magnitude in the simulated samples while retaining an order-one signal efficiency. The second strategy targets incoherent and deep inelastic production, which is subject to larger backgrounds but provides an independent probe. We find that the EIC can explore currently unconstrained photon-coupled ALP parameter space over the mass range $0.1$--$100~\GeV$. At the assumed luminosities, coherent electron--lead scattering gives the strongest projected reach for $m_a\lesssim30~\GeV$, while elastic electron--proton scattering reaches smaller couplings at higher masses. As a byproduct, we compare form factors and collinear photon parton distribution functions (PDFs) as descriptions of photon-initiated scattering from nuclei and protons, and provide references for the corresponding Monte Carlo tools and photon PDF grids.
\end{abstract}

\maketitle

\section{Introduction}
\label{sec:intro}

The axion, a CP-odd pseudo-scalar particle,
was originally introduced 
to address the strong CP problem of quantum chromodynamics (QCD)~\cite{Peccei:1977hh,Peccei:1977ur,Weinberg:1977ma,Wilczek:1977pj}.
Axion-like particles (ALPs) with more general properties feature prominently in a variety of extensions of the Standard Model (SM).
ALPs generically arise as pseudo-Nambu Goldstone bosons (pNGB) of a spontaneously broken approximate global symmetry and are also a common prediction of models with compactified extra dimensions including string theory~\cite{Svrcek:2006yi,Arvanitaki:2009fg}. 
Owing to their pNGB nature, ALPs may naturally be light in comparison to the cutoff scale of the low energy effective theory (EFT) and couple through a variety of derivative interactions to SM fields, leading to a rich phenomenology.
As such, ALPs are a sought-after target of many ongoing and proposed experiments~\cite{Graham:2015ouw,Irastorza:2018dyq,dEnterria:2021ljz,Bauer:2017ris}. 
See Refs.~\cite{ParticleDataGroup:2022pth,Choi:2020rgn,DiLuzio:2020wdo} for recent progress and reviews of axions and axion-like particles. 

The Electron-Ion Collider (EIC), to be built at Brookhaven National Laboratory (BNL) in the near future, will open a new era in precision studies of the strong interaction in nuclei~\cite{Accardi:2012qut,AbdulKhalek:2021gbh}. 
The large collision luminosities and multi-purpose hermetic
detector with excellent particle identification and tracking capabilities, which are required to achieve the primary nuclear physics goals, also make the EIC an excellent venue for searches for new particles beyond the Standard Model (BSM)~\cite{AbdulKhalek:2022hcn}, including ALPs~\cite{Davoudiasl:2021mjy,Oliveira:2021qtq,Liu:2021lan,Balkin:2023gya,Davoudiasl:2024vje,Balkin:2025rtc,Balkin:2026whv,Adhikary:2026rck}, heavy neutral leptons~\cite{Batell:2022ubw,Batell:2022ogj,UrrutiaQuiroga:2026yee}, dark photons~\cite{Yan:2022npz,Davoudiasl:2023pkq,Davoudiasl:2025rpn}, long-lived dark hadrons~\cite{Davoudiasl:2026rqa}, and leptoquarks~\cite{Gonderinger:2010yn,Cirigliano:2021img,Zhang:2022zuz}. The EIC can also probe electroweak interactions through precision measurements of the weak mixing angle~\cite{Zhao:2016rfu} and anomalous $Zb\bar{b}$ coupling~\cite{Yan:2021htf,Li:2021uww}. Indirect searches can constrain operators in the Standard Model effective field theory (SMEFT)~\cite{Boughezal:2020uwq,Cirigliano:2021img,Boughezal:2022pmb,Bissolotti:2023vdw,Wang:2024zns,Delzanno:2024ooj,Deng:2025hio,Bar-Shalom:2026fou}. See also Refs.~\cite{Gao:2024rgl,Davoudiasl:2024fiz} for broader investigations of new physics opportunities at related facilities.

In this work, we investigate the prospects for searching for ALPs 
in the $0.1$--$100~\GeV$ mass range at the  
EIC~\cite{Accardi:2012qut,AbdulKhalek:2021gbh} in both electron--proton and electron--ion collisions.
We focus on a simple, commonly studied benchmark model in which the ALP couples to photons.
As a consequence, the ALP is mainly produced through the photon-photon fusion mechanism, with one initial photon radiated from the electron beam and the other from the proton/ion beam. In this work we consider prompt ALP decays to a pair of photons
leading to a distinctive diphoton resonance signal, which is relevant in the large ALP mass, large coupling regime. 

Due to the composite nature of the ion/proton, the scattering can be either coherent/elastic with the beam ion/proton remaining intact, or inelastic with substantial hadronic activity in the final state. Based on these features, we pursue two complementary strategies to search for photon-coupled ALPs at the EIC. The first exploits coherent electron--ion and elastic electron--proton collisions,\footnote{For heavy ions, the photon content can be separated into coherent and nucleon-resolved components; further details are provided in App.~\ref{app:collinear}. Events in which the heavy ion remains intact arise only from the coherent photon component. By contrast, the nucleon-resolved contribution generally induces nuclear breakup and cannot be cleanly distinguished experimentally from more deeply inelastic processes in which the nucleons are resolved into quarks and gluons.} in which the ion or proton remains intact and continues along the beam direction. These channels are characterized by little or no hadronic activity at the primary vertex, allowing backgrounds associated with inelastic scattering to be efficiently vetoed, similar to the ALP searches in heavy-ion collisions at the LHC~\cite{Knapen:2016moh,CMS:2018erd,ATLAS:2019azn,ATLAS:2020hii,CMS:2024bnt}. Coherent electron--ion production further benefits from the characteristic $Z^2$ enhancement of the nuclear photon flux. The leading irreducible SM backgrounds are one-loop light-by-light scattering and the tree-level double bremsstrahlung process. At the benchmark luminosities used in this study, coherent electron--lead scattering gives the strongest projected sensitivity for $m_a\lesssim 30~\GeV$, while elastic electron--proton scattering is more sensitive at higher masses. The second strategy targets inelastic production, including inclusive incoherent and deep inelastic scattering (DIS) in electron--ion collisions and DIS in electron--proton collisions. Although these channels face sizable SM backgrounds from DIS processes and are generally less sensitive than the coherent-ion and elastic-proton searches, they provide complementary probes and can access currently unexplored regions of photon-coupled ALP parameter space.

The prospects for probing photon-coupled ALPs at the EIC have been explored previously in 
Refs.~\cite{Oliveira:2021qtq,Liu:2021lan,Balkin:2023gya}.
Ref.~\cite{Oliveira:2021qtq} presented benchmark calculations of several ALP production cross sections over the full phase space of electron--nucleus scattering, but did not derive sensitivity projections. 
Ref.~\cite{Liu:2021lan} studied ALPs produced through DIS in electron--proton and electron--lead collisions. 
Ref.~\cite{Balkin:2023gya} studied coherent ALP production at the EIC for both prompt and displaced decays. Compared to these studies, we carry out detailed simulations of the SM light-by-light and double bremsstrahlung backgrounds for the coherent electron--ion channel and develop a boosted decision tree (BDT) analysis to mitigate these backgrounds. We also explore the capability of the EIC to probe ALPs in elastic electron--proton collisions. 
For studies exploring the sensitivity of the EIC to ALPs with more general couplings, see Refs.~\cite{Davoudiasl:2021mjy,Davoudiasl:2024vje,Balkin:2025rtc,Balkin:2026whv,Adhikary:2026rck}. 

A realistic description of photon-initiated scattering from a composite nucleus or proton requires accounting for its electromagnetic structure. This can be achieved either through electromagnetic form factors, which retain the full scattering kinematics, or through photon parton distribution functions (PDFs) within the collinear factorization framework. 
Published studies and event generators treat the coherent and nucleon-resolved components differently. 
While Refs.~\cite{Davoudiasl:2021mjy,Oliveira:2021qtq} incorporated the dominant coherent nuclear contribution using nuclear form factors~\cite{Klein:1999qj,Bjorken:2009mm}, the subdominant nucleon-resolved incoherent and inelastic components, which receive contributions from both protons~\cite{Xie:2021equ,Harland-Lang:2019pla,Cridge:2021pxm,Bertone:2017bme,NNPDF:2024djq} and neutrons~\cite{Xie:2023qbn,Harland-Lang:2019pla,Cridge:2021pxm}, were not included. In this work, we compare the form-factor and PDF approaches for both the ALP signal and its SM backgrounds. For the PDF approach, we use the LUXqed formalism~\cite{Manohar:2016nzj,Manohar:2017eqh}, based on collinear factorization~\cite{Collins:1989gx}, to construct coherent/elastic, incoherent, and inelastic photon PDFs. The resulting distributions can be interfaced directly with general-purpose Monte Carlo generators such as \texttt{MadGraph}~\cite{Alwall:2014hca,Frederix:2018nkq} and \texttt{Whizard}~\cite{Kilian:2007gr,Moretti:2001zz,Christensen:2010wz}. Further details of the coherent photon PDF are provided in App.~\ref{app:collinear}.

The rest of the paper is organized as follows. In Sec.~\ref{sec:model}, we introduce the photon-coupled ALP benchmark model, discuss its production at the EIC, and identify the parameter region in which its decays are prompt. The general characteristics of the ALP signals and backgrounds in the coherent electron--ion and elastic electron--proton scattering at the EIC and the corresponding search strategies are explored in Sec.~\ref{sec:coherent}. Following this, we examine ALPs produced via  incoherent and  deep inelastic scattering in both the electron--ion and electron--proton modes in Sec.~\ref{sec:inclusive}. Our conclusions and outlook are presented in Sec.~\ref{sec:conclusions}.

\section{Photon-coupled ALP model and the EIC search strategies}
\label{sec:model}
In this section, we introduce a simplified benchmark model containing an ALP $a$ coupled to photons, to be considered throughout this work. The effective Lagrangian can be written as
\begin{equation}
\label{eq:Lag}
\Delta\calL=\frac{1}{2}\partial_\mu a \, \partial^\mu a
-\frac{1}{2}m_a^2 a^2-
g_{a\gamma\gamma}\, aF_{\mu\nu}\widetilde{F}^{\mu\nu},
\end{equation}
where $F_{\mu\nu}$ is the photon field strength tensor, $\widetilde{F}^{\mu\nu}=\epsilon^{\mu\nu\lambda\rho}F_{\lambda\rho}/2$ is the dual field strength tensor, $m_a$ is the ALP mass, and $g_{a\gamma\gamma}$ is the ALP-photon coupling which has dimension of inverse energy.
It is also common in the literature to relate this coupling to a scale $\Lambda$ according to $g_{a\gamma\gamma}=1/(4\Lambda)$. See Refs.~\cite{CMS:2018erd,ATLAS:2020hii} for examples.

\begin{figure}
    \centering
    \includegraphics[width=0.7\textwidth]{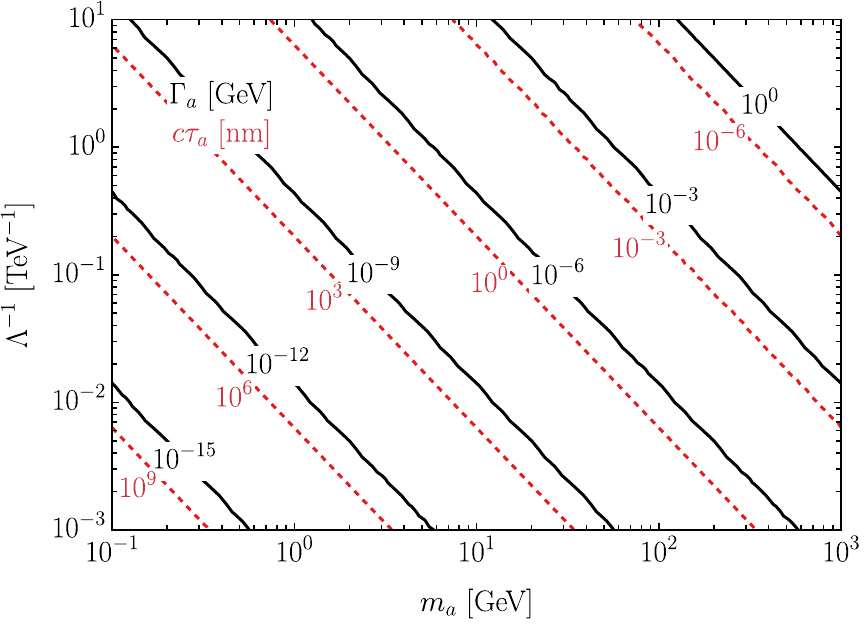}
    \caption{The photon-coupled ALP decay width $\Gamma_a~[\GeV]$ and proper decay length $c\tau_a~[\nm]$ in the $(m_a,\Lambda^{-1})$ plane. }
    \label{fig:decay}
\end{figure}

The ALP-photon coupling causes the decay $a\rightarrow \gamma\gamma$ with decay width 
\begin{equation}\label{eq:decay}
\Gamma_a=\Gamma(a\to\gamma\gamma)=\frac{m_a^3}{4\pi}g_{a\gamma\gamma}^2 \, .
\end{equation}
In Fig.~\ref{fig:decay}, we show the numerical values of decay width $\Gamma_a$ and the corresponding proper decay length $c\tau_a=c/\Gamma_a$ in the parameter space $m_a\in[10^{-1},10^3]~\GeV$ and $\Lambda^{-1}\in[10^{-3},10]~\TeV^{-1}$.
We see that the ALP decay width spans from $10^{-15}~\GeV$ up to $1~\GeV$. 
Furthermore, Fig.~\ref{fig:decay} shows that the proper decay length can range from $10^{-9}~\nm$ (short-lived) to $10^{9}~\nm$ (long-lived). In the parameter space $m_a\in[10^{-1},10^{2}]~\GeV$ and $\Lambda^{-1}\in[10^{-2},1]~\TeV^{-1}$ of interest to us in this work, the ALP will typically decay promptly at the EIC and manifest as a narrow diphoton resonance. 
In the small corner around $(m_a,\Lambda^{-1})\sim(10^{-1}~\GeV,10^{-2}~\TeV^{-1})$, the ALP decay length can reach the centimeter scale, which we discuss in more detail later.\,\footnote{For smaller couplings and masses, the ALP can be long lived and lead to displaced decay signatures, as considered in earlier work~\cite{Balkin:2023gya}. We do not consider such signatures in this work. }

We consider ALP production in electron--ion and electron--proton collisions at the EIC.
For the case of electron--proton collisions, we take the beam energies and luminosity as~\cite{Accardi:2012qut,AbdulKhalek:2021gbh}
\begin{equation}\label{eq:epbeam}
E_e=18~\GeV,~ E_p=275~\GeV,~\mathcal{L}=100~\textrm{fb}^{-1}.
\end{equation}
For electron--ion collisions, we take lead ($^{208}_{~82}$Pb) as the ion beam and use the benchmark parameters
\begin{equation}\label{eq:eAbeam}
E_e=18~\GeV,~ E_A=110A~\GeV,~\calL_{e\mathrm{Pb}}=10~\textrm{fb}^{-1},
\end{equation}
where $A=208$ and $\calL_{e\mathrm{Pb}}$ denotes the integrated luminosity per Pb nucleus. We adopt this optimistic luminosity benchmark for comparison with the coherent ALP projections of Ref.~\cite{Balkin:2023gya}. The achievable exposure depends on the EIC running configuration. For other ions of charge $Z$, the beam energy at the same magnetic rigidity scales approximately as $E_A\sim Z E_p$.

\begin{figure}
\centering
\subfigure[]{\includegraphics[width=0.32\linewidth]{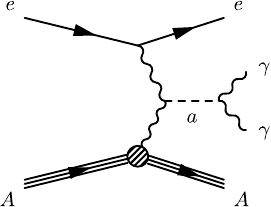}\label{feyn:alp}}
\subfigure[]{\includegraphics[width=0.32\textwidth]{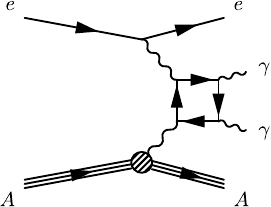}\label{feyn:box}}
\subfigure[]{\includegraphics[width=0.32\linewidth]{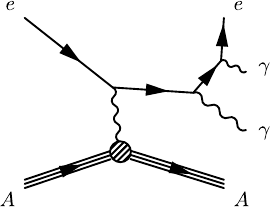}\label{feyn:doub-brem}}
\caption{Representative Feynman diagrams for (a) ALP production, (b) light-by-light background, and (c) double bremsstrahlung background.}
\label{fig:feyn}
\end{figure}

As shown in Fig.~\ref{feyn:alp},  ALP production in  electron--ion collisions proceeds via photon-photon fusion. 
For a heavy nucleus $(A,Z)$, the photon content consists of coherent, 
incoherent,
and deep inelastic components, characterized by the corresponding scattering processes. When the photon wavelength, characterized by the inverse virtuality $\lambda\sim1/Q$, is comparable to or larger than the nuclear radius $R_A$, the nucleus mainly interacts coherently. As the wavelength decreases down to the nucleon size $R_{p,n}$, the internal nucleons are resolved, corresponding to the incoherent regime. As the virtuality $Q$ increases further, the quark and gluon parton structure of the nucleon is revealed, corresponding to the deep inelastic scattering regime. In electron--proton collisions, coherent scattering coincides with elastic scattering.
In Sec.~\ref{sec:coherent}, we analyze ALP production in electron--ion coherent scattering and in electron--proton elastic scattering using both four-body phase-space integration and the collinear PDF approach. Overall, we find good agreement between the two approaches, as shown in detail in Appendices~\ref{app:MC4FF} and \ref{app:collinear}. In Sec.~\ref{sec:inclusive}, we analyze incoherent ALP production in electron--ion collisions and deep inelastic ALP production in both beam modes. 

\section{Coherent/elastic $eA$ and $ep$ channels}
\label{sec:coherent}

In this section, we focus on ALP production via photon-photon fusion in coherent (elastic) scattering in which the ion (proton) remains intact throughout the collision (Fig.~\ref{feyn:alp}).  In electron--ion collisions, coherent ALP production benefits from a $Z^2$ enhancement due to the coherent coupling of the photon to the nuclear charge. Moreover, coherent electron--ion scattering and elastic electron--proton scattering are characterized by relatively low backgrounds compared to the inelastic channels discussed in Sec.~\ref{sec:inclusive}.

For the coherent/elastic channels, the main backgrounds come from the light-by-light (LbL) and the double bremsstrahlung  
processes, as shown in Figs.~\ref{feyn:box} and \ref{feyn:doub-brem}. The coherent/elastic scatterings for both the signal and backgrounds  
can be calculated either with the four-body phase space integration as developed in App.~\ref{app:MC4FF}, or with collinear PDFs interfaced with \texttt{MadGraph}~\cite{Alwall:2014hca,Frederix:2018nkq} or \texttt{Whizard}~\cite{Kilian:2007gr,Moretti:2001zz,Christensen:2010wz}, with both methods yielding results in good agreement, as demonstrated in App.~\ref{app:collinear}. 
Furthermore, both the ALP signal and LbL processes can be reliably modeled with an adapted version of \texttt{SuperChic}~\cite{Harland-Lang:2018iur,Harland-Lang:2020veo}. 

\begin{figure}
\centering
\includegraphics[width=0.49\textwidth]{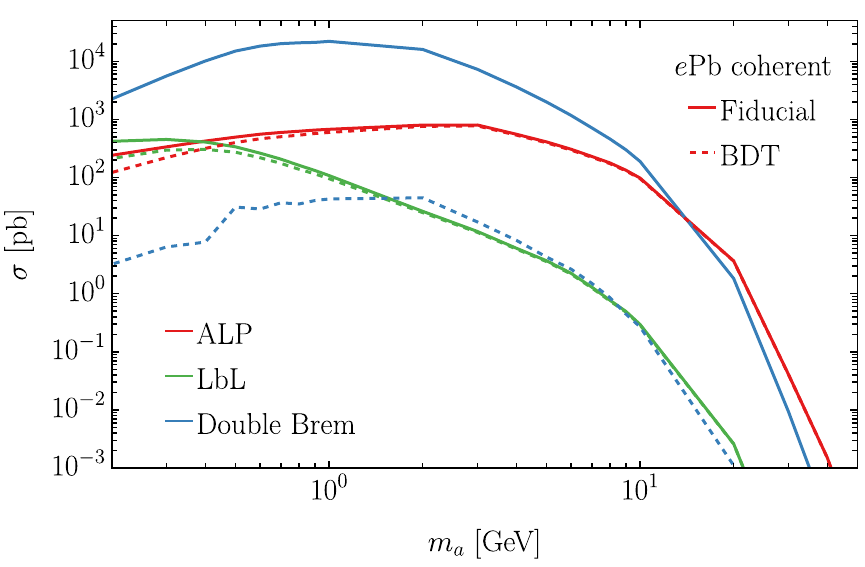}
\includegraphics[width=0.49\textwidth]{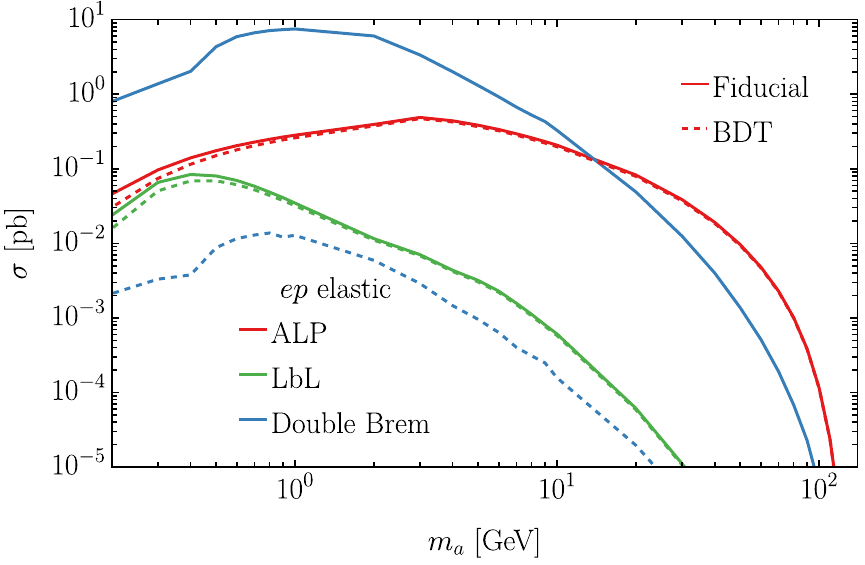}  
\caption{The benchmark fiducial and BDT optimized cross sections for ALP production in electron--lead (left) and electron--proton (right) collisions at the EIC, in comparison with the corresponding double bremsstrahlung and LbL backgrounds. Here we fix the ALP-photon coupling $g_{a\gamma\gamma}=1/(4\Lambda)$ with $\Lambda=1~\TeV$. The fiducial double bremsstrahlung curve before the BDT cut in the left panel uses the photon separation described in App.~\ref{app:MC4FF}.} 
\label{fig:ePbxs}
\end{figure}

We present the fiducial ALP production cross section in Fig.~\ref{fig:ePbxs}. Here the fiducial region is defined by the following basic pre-selection cuts,
\begin{equation}\label{eq:cutpho}
E_\gamma>1~\GeV, ~~|\eta_\gamma|<3.5,~~\Delta R_{\gamma\gamma,\gamma\ell,\gamma j}>0.4,
\end{equation}
where, as is standard, $\eta$ and $\Delta R=\sqrt{(\Delta\eta)^2+(\Delta\phi)^2}$ denote pseudorapidity and separation distance, respectively.

\begin{figure}
    \centering
    \includegraphics[width=0.49\textwidth]{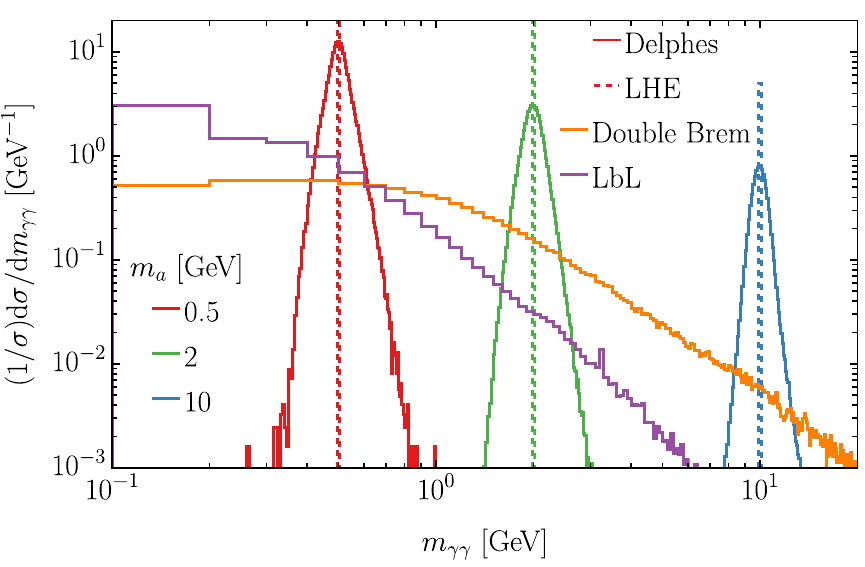}
    \includegraphics[width=0.49\textwidth]{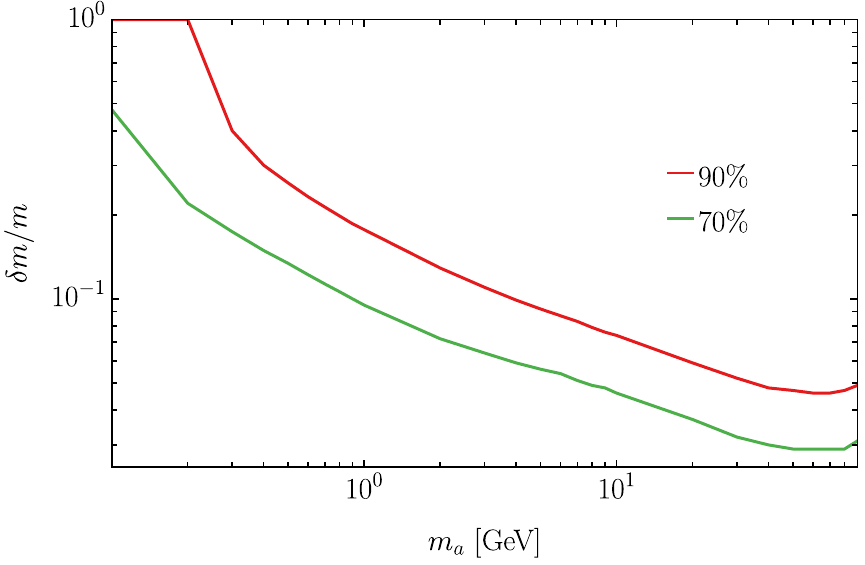}
    \caption{Left: the invariant mass distribution before (LHE) and after (Delphes) the fast detector simulations with \texttt{Delphes}. Right: the relative invariant mass resolution with 70\% and 90\% efficiency.     }
    \label{fig:maa}
\end{figure}

As is evident from  Fig.~\ref{fig:decay}, the ALP is extremely narrow, with a decay width that is well below the EIC energy resolution.
Consequently, the detection efficiency for the diphoton resonance depends critically on the detector energy resolution.
In order to quantify the detector impact on the diphoton invariant mass reconstruction, we perform a fast detector simulation using \texttt{Delphes}~\cite{deFavereau:2013fsa}, with the detector card~\cite{Arratia:2021uqr} based on the EIC Yellow Report~\cite{AbdulKhalek:2021gbh}. From this simulation, we obtain the diphoton invariant mass spectra before and after detector smearing, as shown in Fig.~\ref{fig:maa}, which are used to determine the corresponding invariant mass resolution.
We find that the invariant mass spectra are  largely independent of the production channel, i.e., coherent, incoherent, or inelastic scattering. 
We define the detection efficiency as the fraction of diphoton events whose reconstructed invariant mass falls within a symmetric window around the ALP mass, 
$[m_a-\delta m,m_a+\delta m]$,
where $\delta m$ is chosen to yield a target efficiency of 70\% or 90\%.
The relative resolution $\delta m/m_a$ as a function of the ALP mass $m_a$ is presented in Fig.~\ref{fig:maa} (right). For a window containing 70\% of the signal, $\delta m/m_a$ falls from about 50\% at $m_a=0.1~\GeV$ to 3--5\% above $10~\GeV$.  We note that Ref.~\cite{Balkin:2023gya} employs an earlier ECCE detector design~\cite{Bock:2022lwp}, leading to a somewhat better invariant mass resolution, corresponding to a mildly optimistic detector scenario relative to the detector configuration considered here.

\begin{figure}
    \centering
    \includegraphics[width=0.32\textwidth]{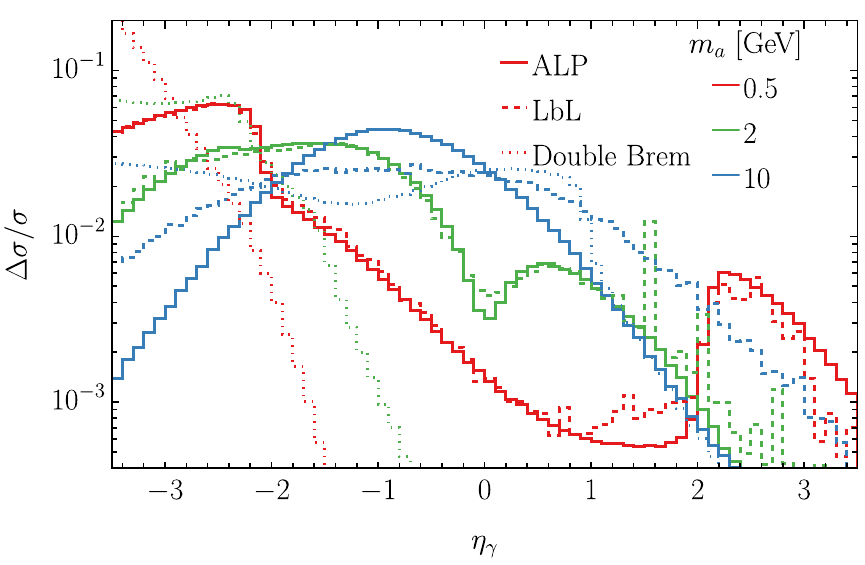}    
    \includegraphics[width=0.32\textwidth]{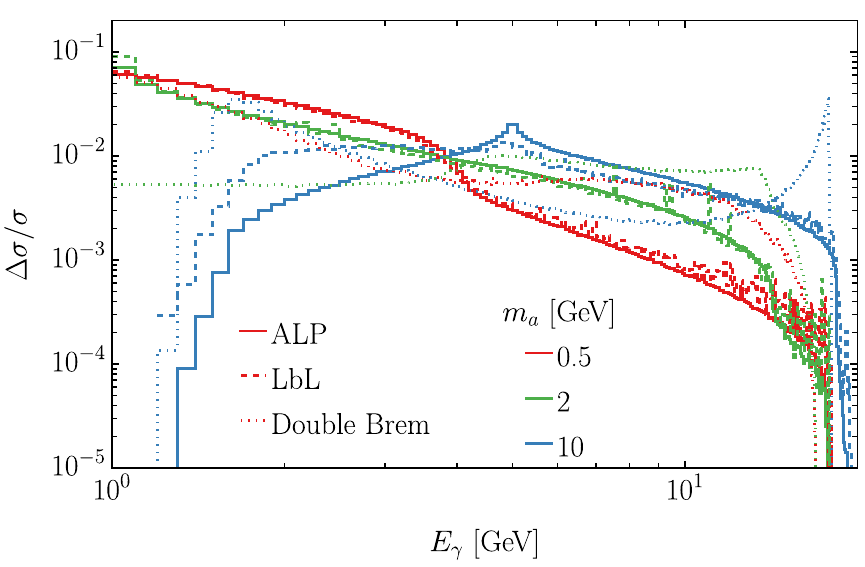}
    \includegraphics[width=0.32\textwidth]{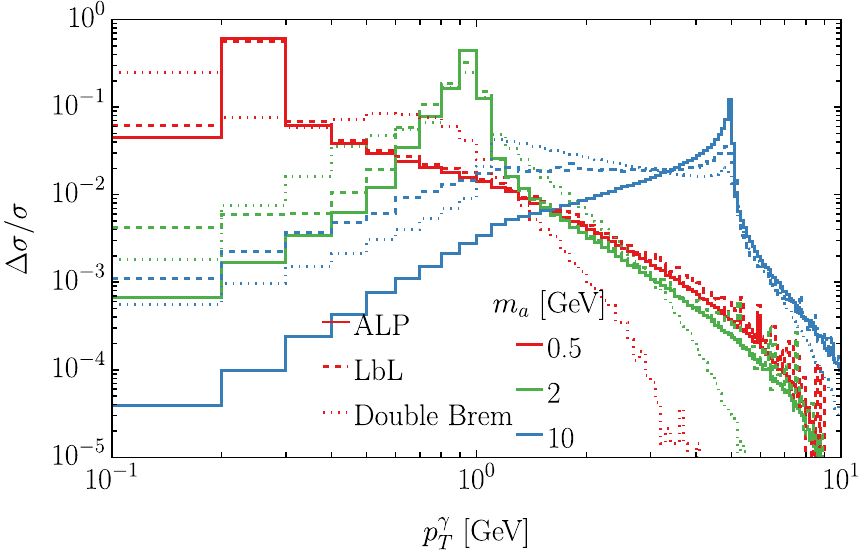}
    \includegraphics[width=0.32\textwidth]{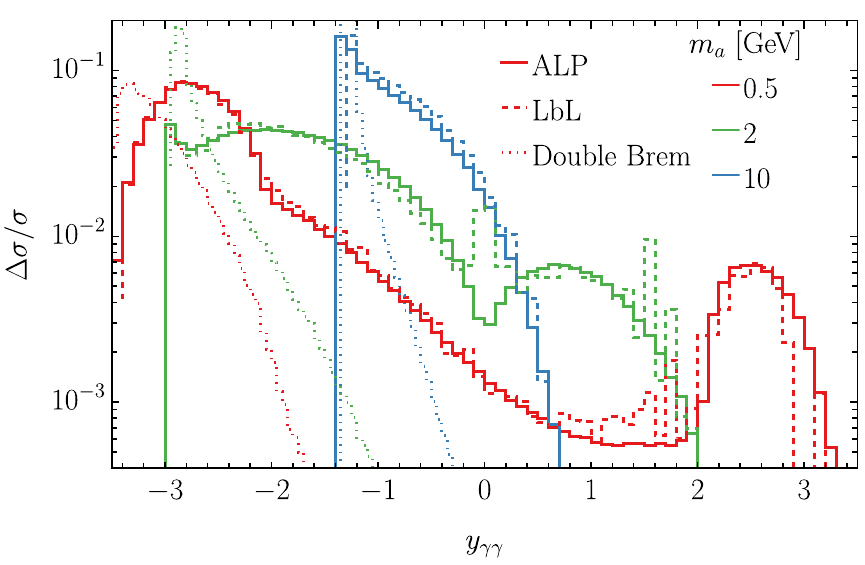}    
    \includegraphics[width=0.32\textwidth]{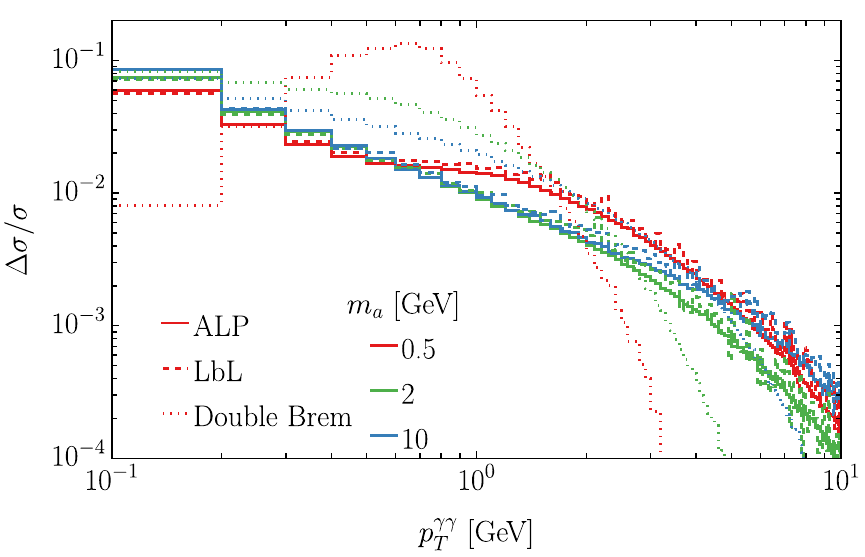}
    \includegraphics[width=0.32\textwidth]{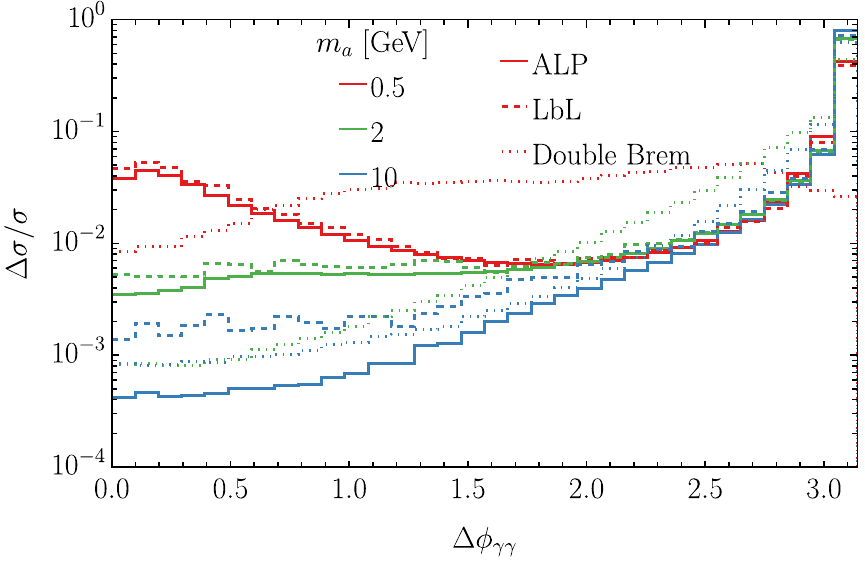}     
    \caption{Normalized event distributions in  electron--lead collisions for a few representative kinematic variables after applying the invariant mass cut and the fiducial cuts in Eq.~(\ref{eq:cutpho}): (upper) photon pseudorapidity $\eta_\gamma$, energy  $E_\gamma$, and transverse momentum $p_T^\gamma$; (lower) photon-pair rapidity $y_{\gamma\gamma}$, transverse momentum $p_T^{\gamma\gamma}$, and azimuthal angle difference $\Delta\phi_{\gamma\gamma}$.    }
    \label{fig:kinALPvsLBL}
\end{figure}

As mentioned above, the main backgrounds to the ALP diphoton resonance signal come from LbL scattering in Fig.~\ref{feyn:box} and double bremsstrahlung in Fig.~\ref{feyn:doub-brem}.~\footnote{For $m_a$ close to the masses of certain pseudoscalar mesons, such as $\pi^0$, $\eta$, etc., there can be additional large diphoton backgrounds, which may limit the sensitivity in the corresponding narrow mass ranges. See also Ref.~\cite{Balkin:2023gya} for discussion. }
After applying the invariant mass cut and the fiducial cuts in Eq.~(\ref{eq:cutpho}), we compare the kinematic distributions of the ALP signal for ALP masses of 0.5, 2, and 10 GeV with the background processes in Fig.~\ref{fig:kinALPvsLBL}.
The ALP signal and the LbL background share several kinematic features because both processes are initiated by two photons.
The photon transverse momentum distribution exhibits a prominent Jacobian peak around $p_T^\gamma\sim m_a/2$.
At low ALP masses, the photon pseudorapidity distribution features a large forward peak and a smaller backward peak, which merge and become more central as the ALP mass increases.
For the longitudinal convention in Fig.~\ref{fig:kinALPvsLBL}, the ion travels along $+z$ and the electron along $-z$. The diphoton rapidity has an approximate lower bound at small $p_T^{\gamma\gamma}$,
\begin{equation}
y_{\gamma\gamma}\gtrsim\max\left[-\eta_{\gamma}^{\rm cut},\ln\left(\frac{m_a}{2E_e}\right)\right],
\end{equation}
where $\eta_\gamma^{\rm cut}=3.5$. The two terms follow from the photon acceptance and the electron beam energy, respectively.
For this reason, the single-photon pseudorapidity distribution shifts toward the central region as the ALP mass increases, a consequence of the resonant kinematics. A similar behavior is expected for the LbL background once an invariant mass window around $m_a$ is imposed.
The azimuthal angle difference indicates that both the ALP signal and the LbL background favor a back-to-back configuration, $\Delta\phi_{\gamma\gamma}\sim\pi$. At low ALP masses, a secondary peak also appears near $\Delta\phi_{\gamma\gamma}\sim0$, corresponding to collimated photons in the boosted regime.
Meanwhile, the ALP signal and the LbL background both exhibit a steeply falling photon pair transverse momentum distribution $p_T^{\gamma\gamma}$. In contrast, for a low mass window the double bremsstrahlung background is concentrated at $p_T^{\gamma\gamma} \lesssim 1~\GeV$, driven by a threshold effect associated with the $E_\gamma$ cut.

\begin{figure}
    \centering
    \includegraphics[width=0.32\linewidth]{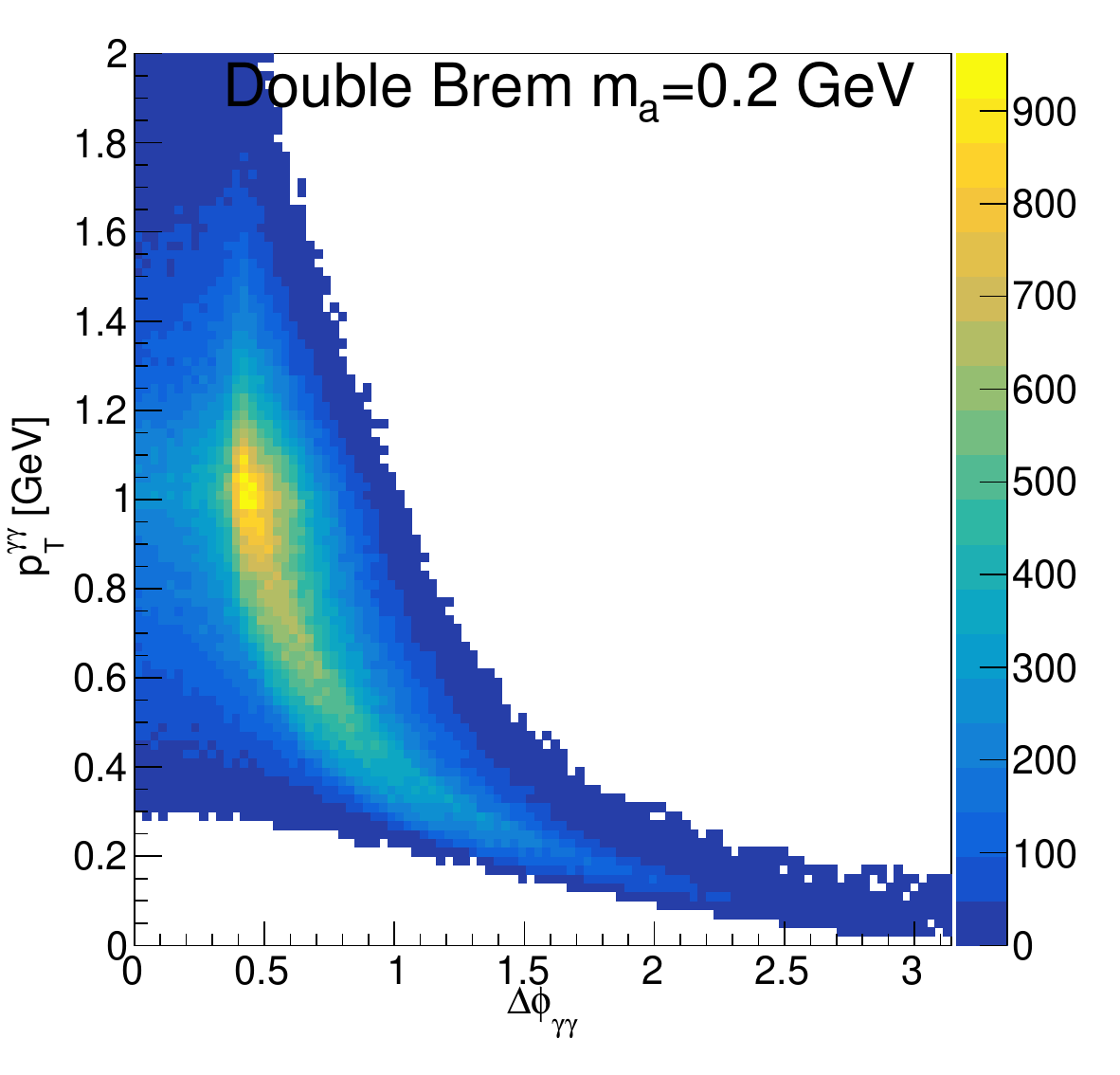}
    \includegraphics[width=0.32\linewidth]{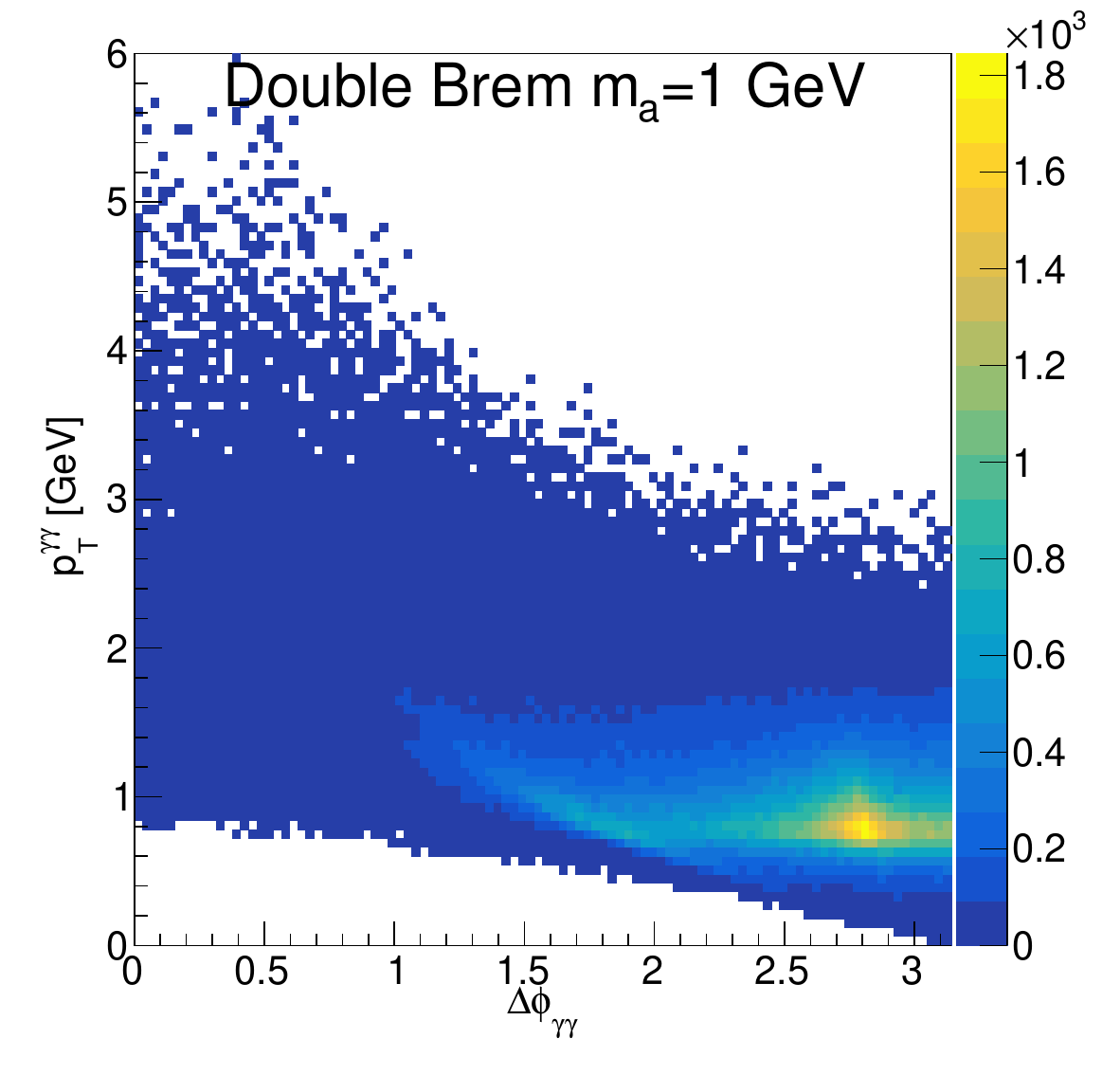}
    \includegraphics[width=0.32\linewidth]{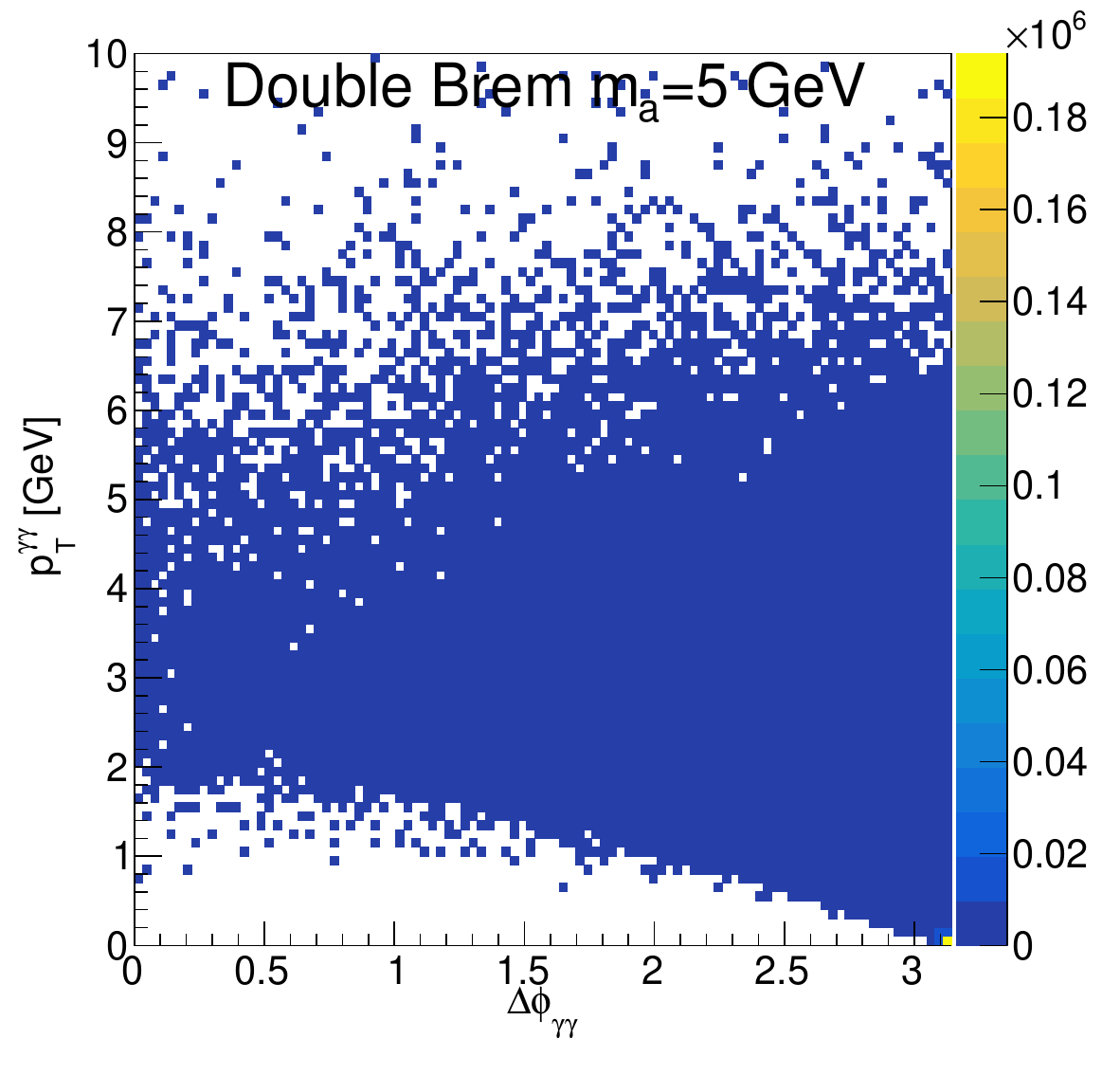}
    \includegraphics[width=0.32\linewidth]{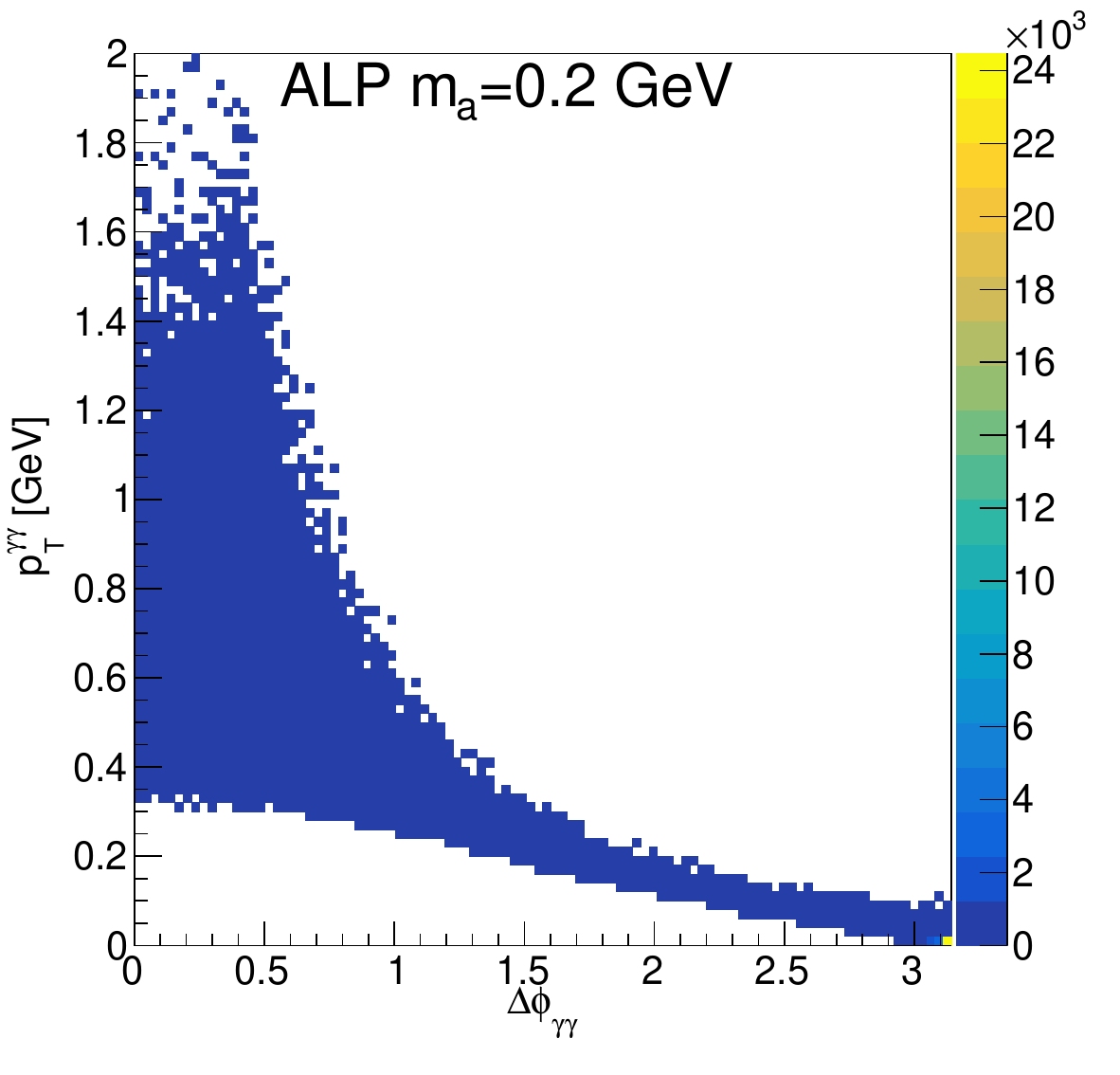}
    \includegraphics[width=0.32\linewidth]{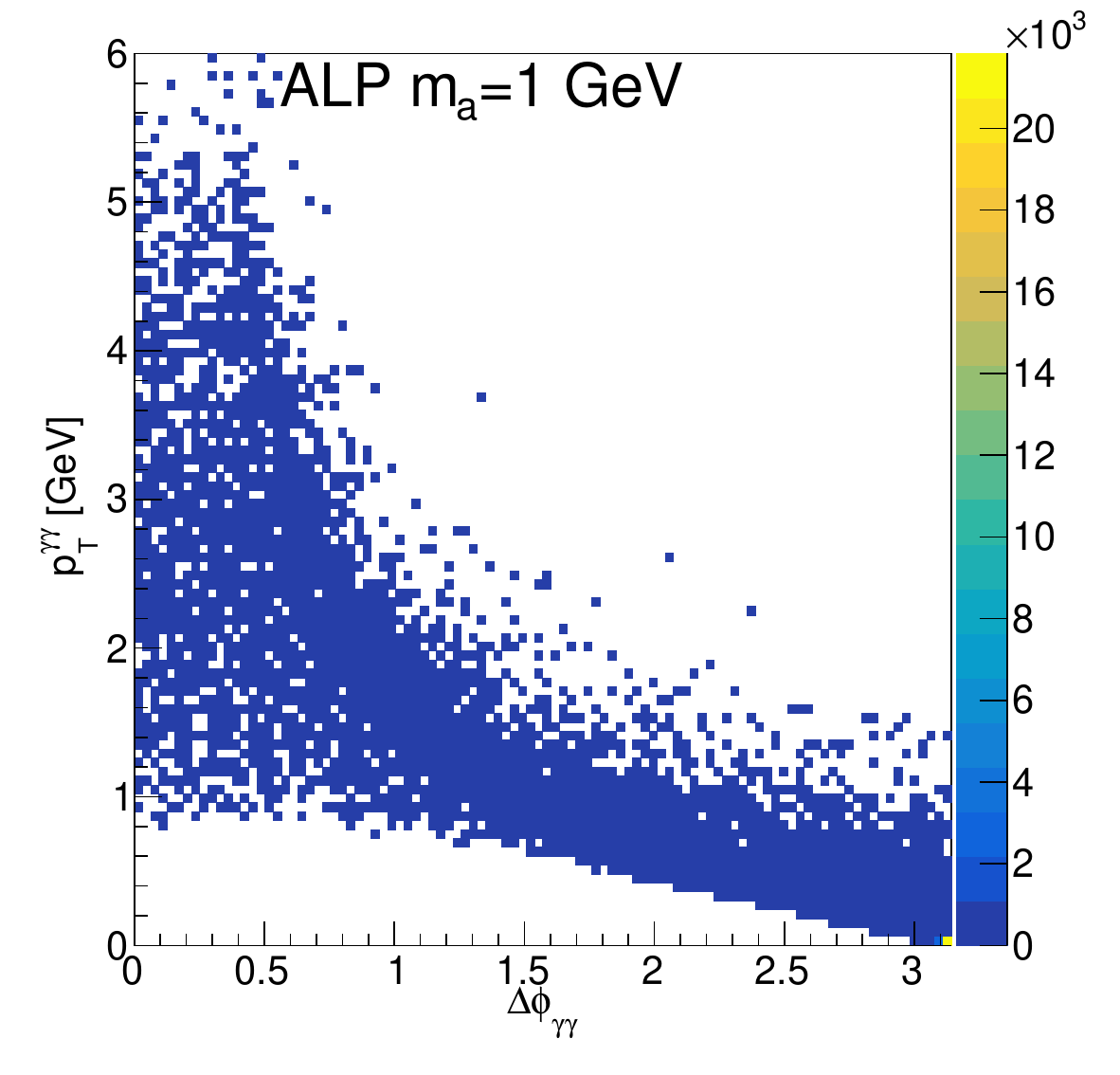}
    \includegraphics[width=0.32\linewidth]{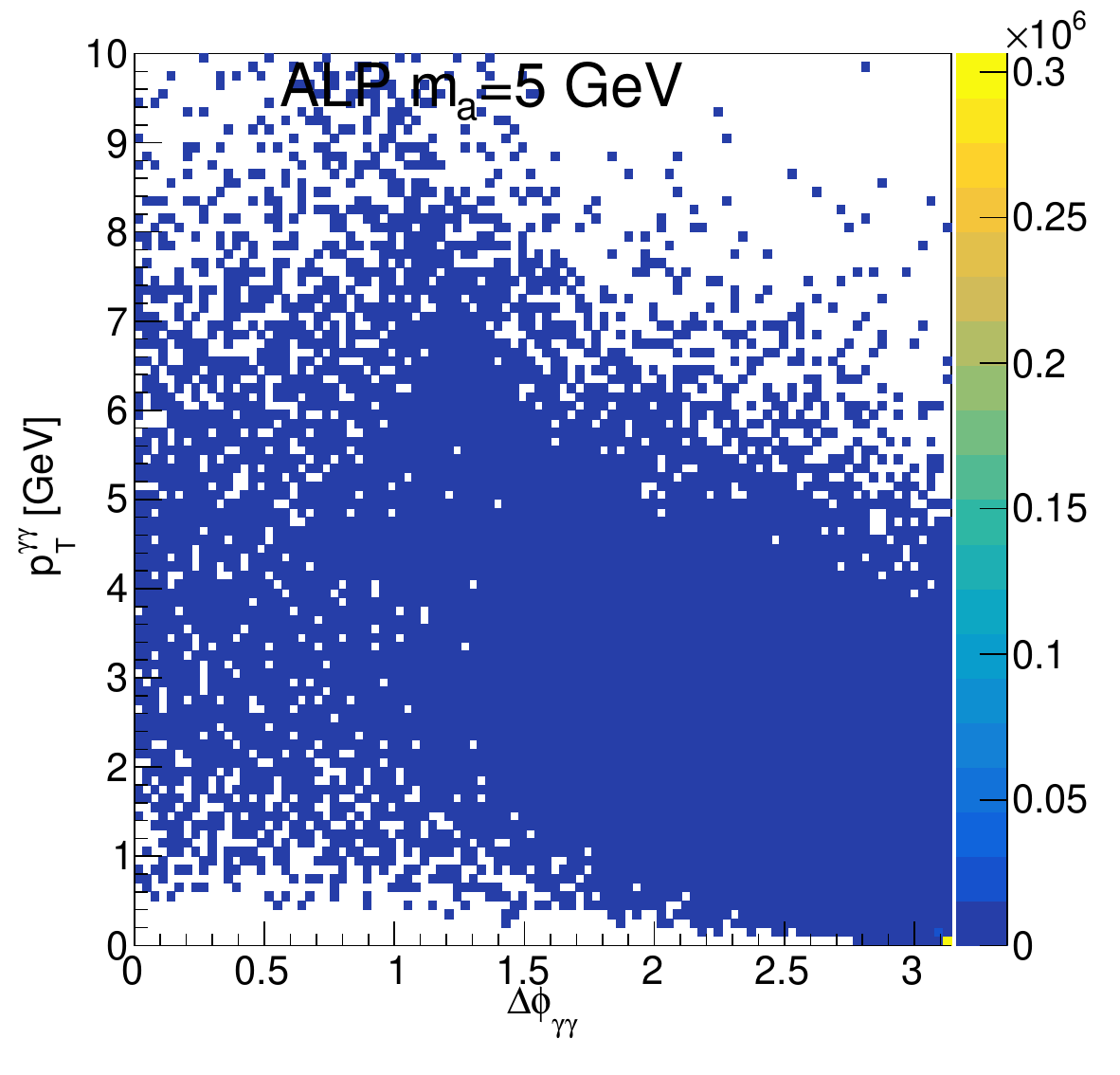}     
    \caption{Event distributions in  electron--lead collisions showing the correlation between the photon pair azimuthal angle separation $\Delta\phi_{\gamma \gamma}$ and diphoton transverse momentum $p_T^{\gamma\gamma}$ for the double bremsstrahlung (upper) and the ALP production (lower), with the ALP masses $m_a=0.2$ (left), 1 (middle), and 5 (right) GeV.  
    }
    \label{fig:dphi2pt}
\end{figure}

\begin{figure}
    \centering
    \includegraphics[width=0.32\linewidth]{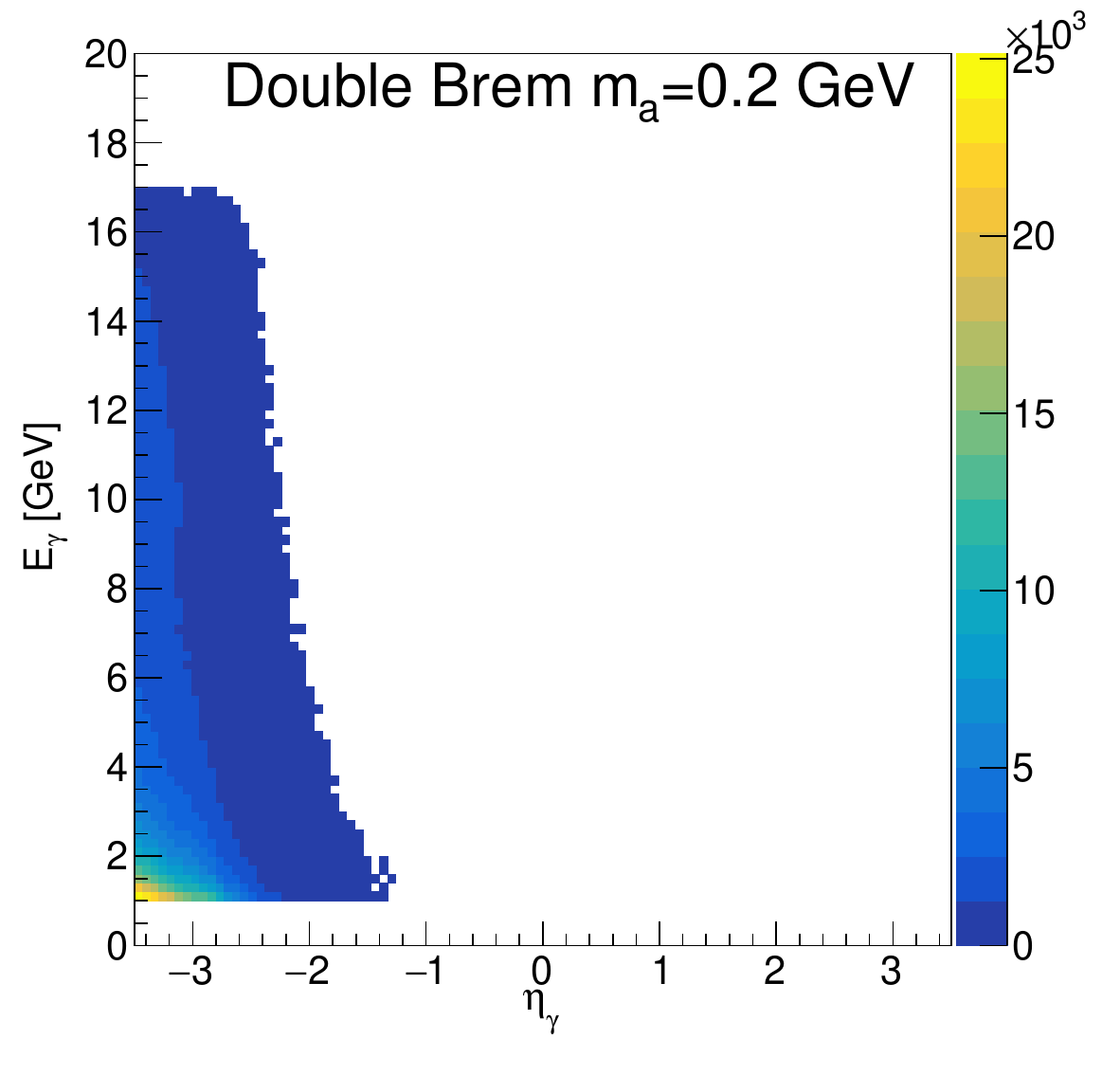}
    \includegraphics[width=0.32\linewidth]{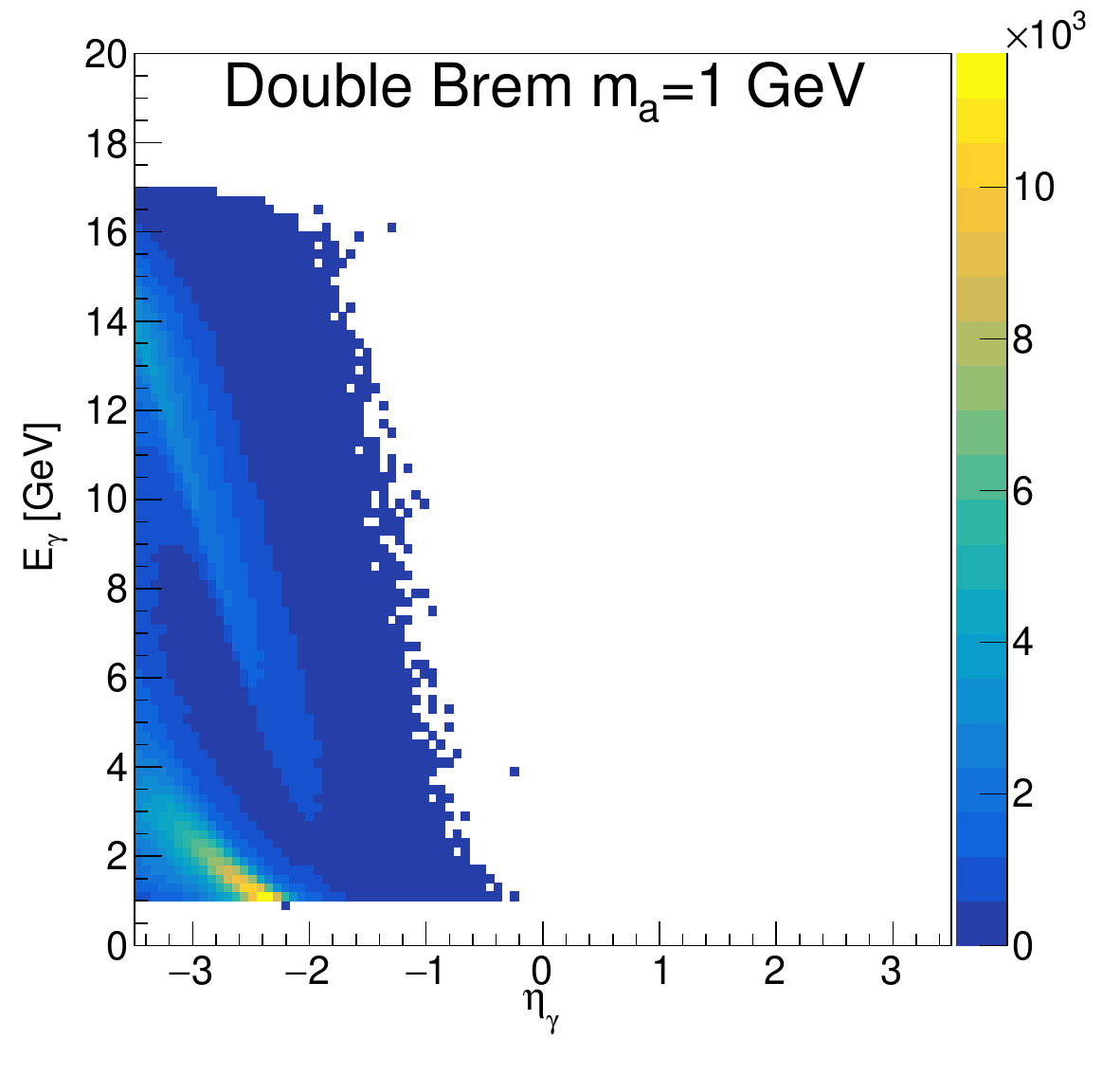}
    \includegraphics[width=0.32\linewidth]{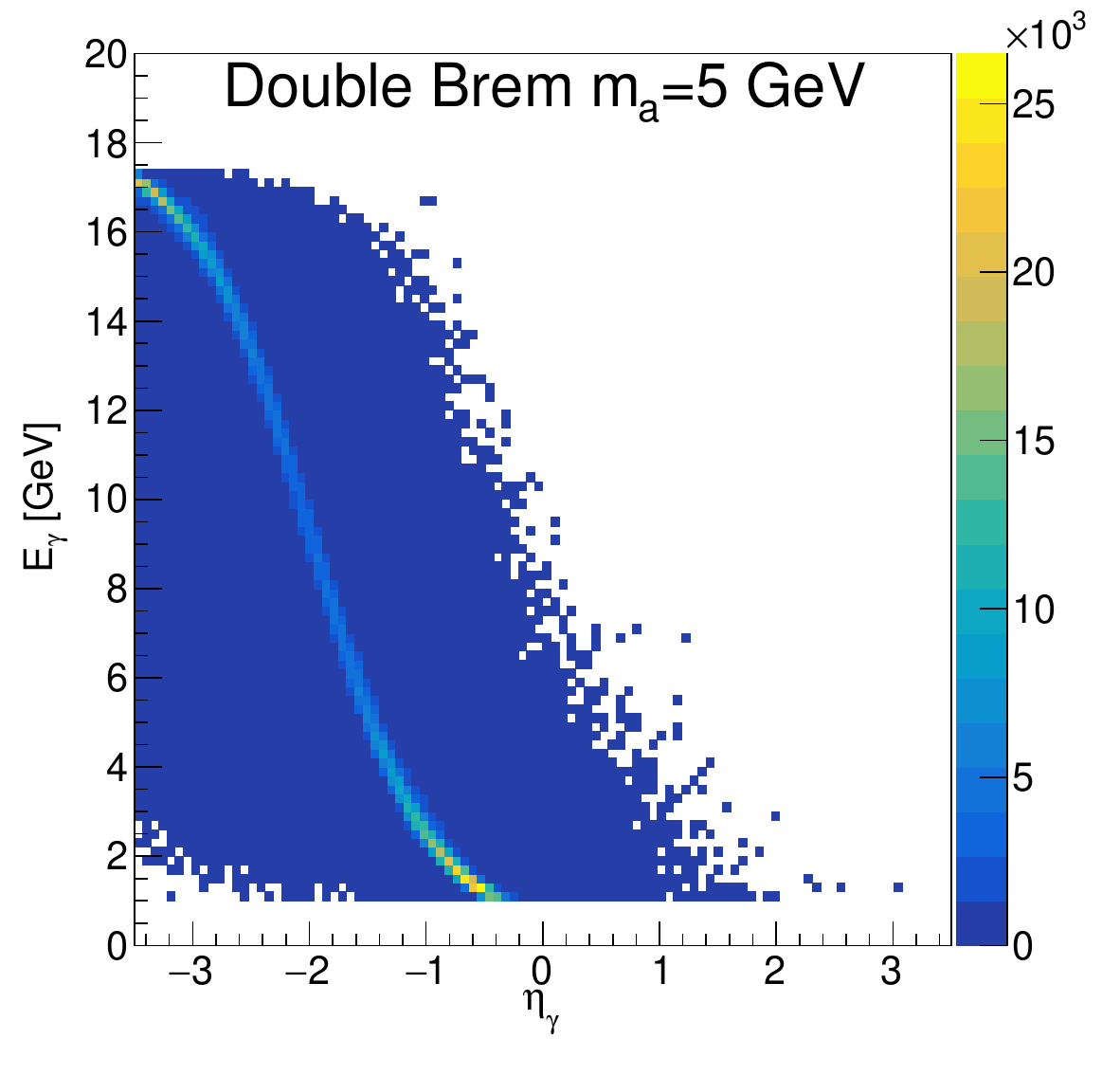}
    \includegraphics[width=0.32\linewidth]{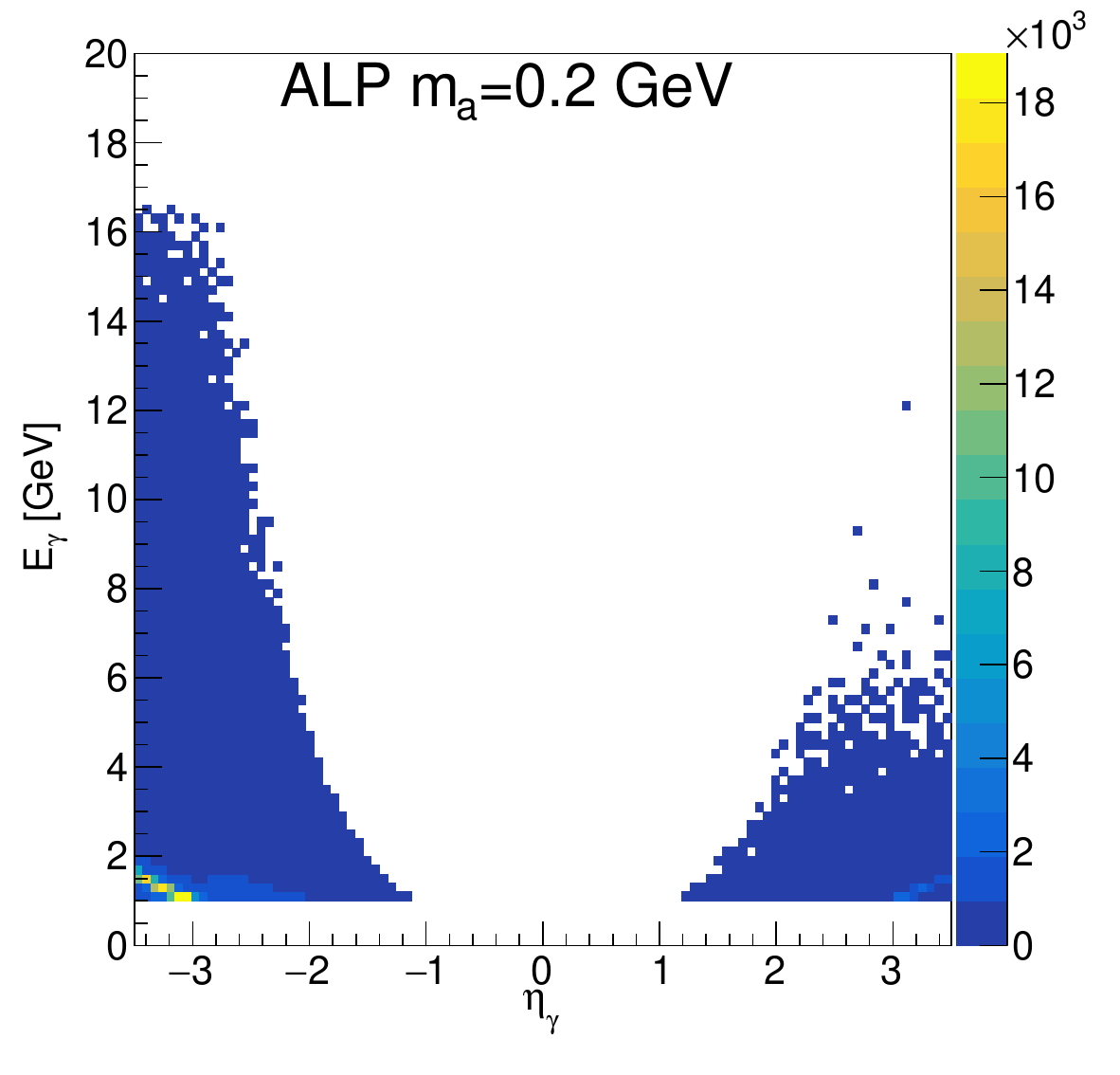}
    \includegraphics[width=0.32\linewidth]{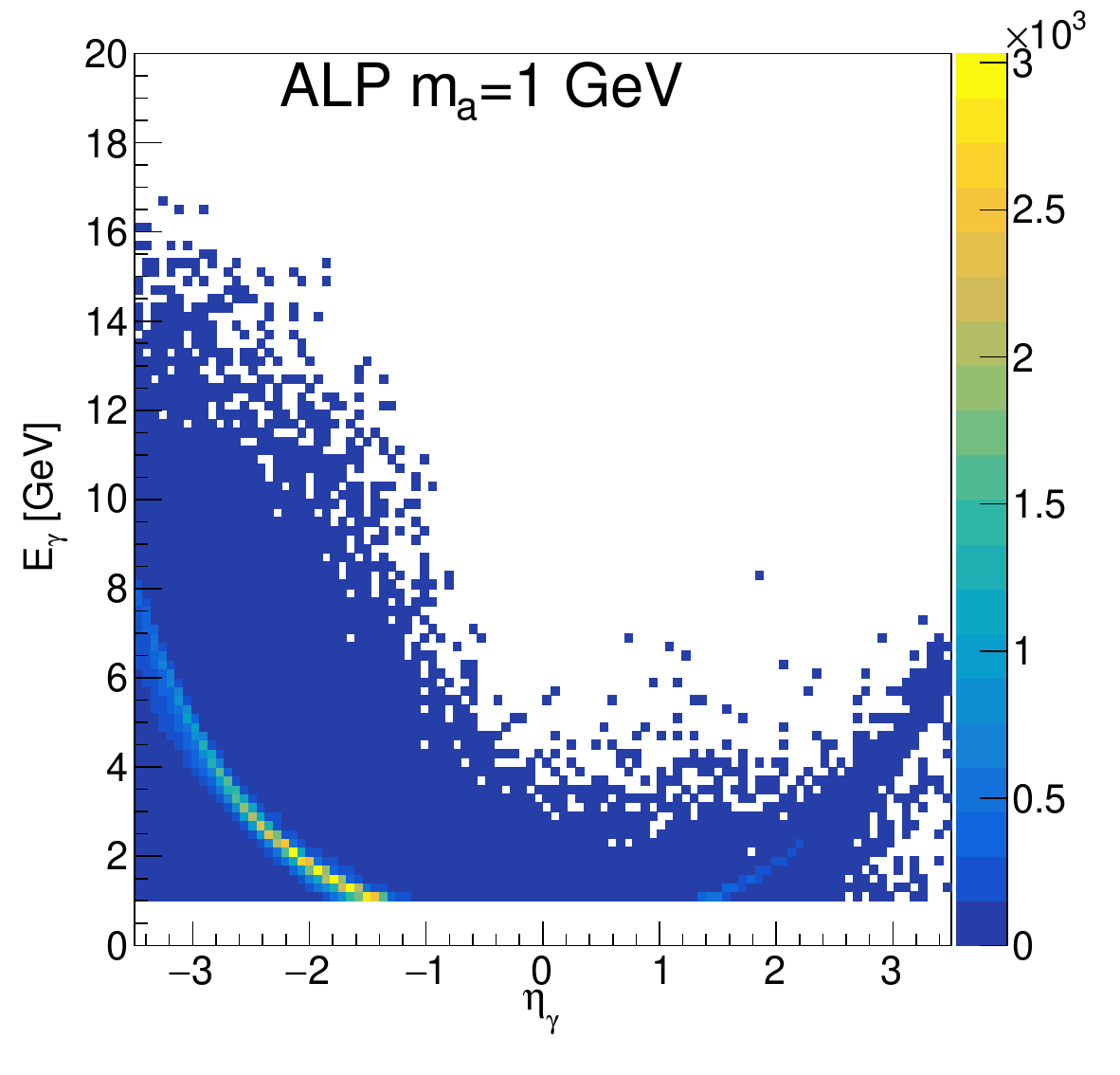}
    \includegraphics[width=0.32\linewidth]{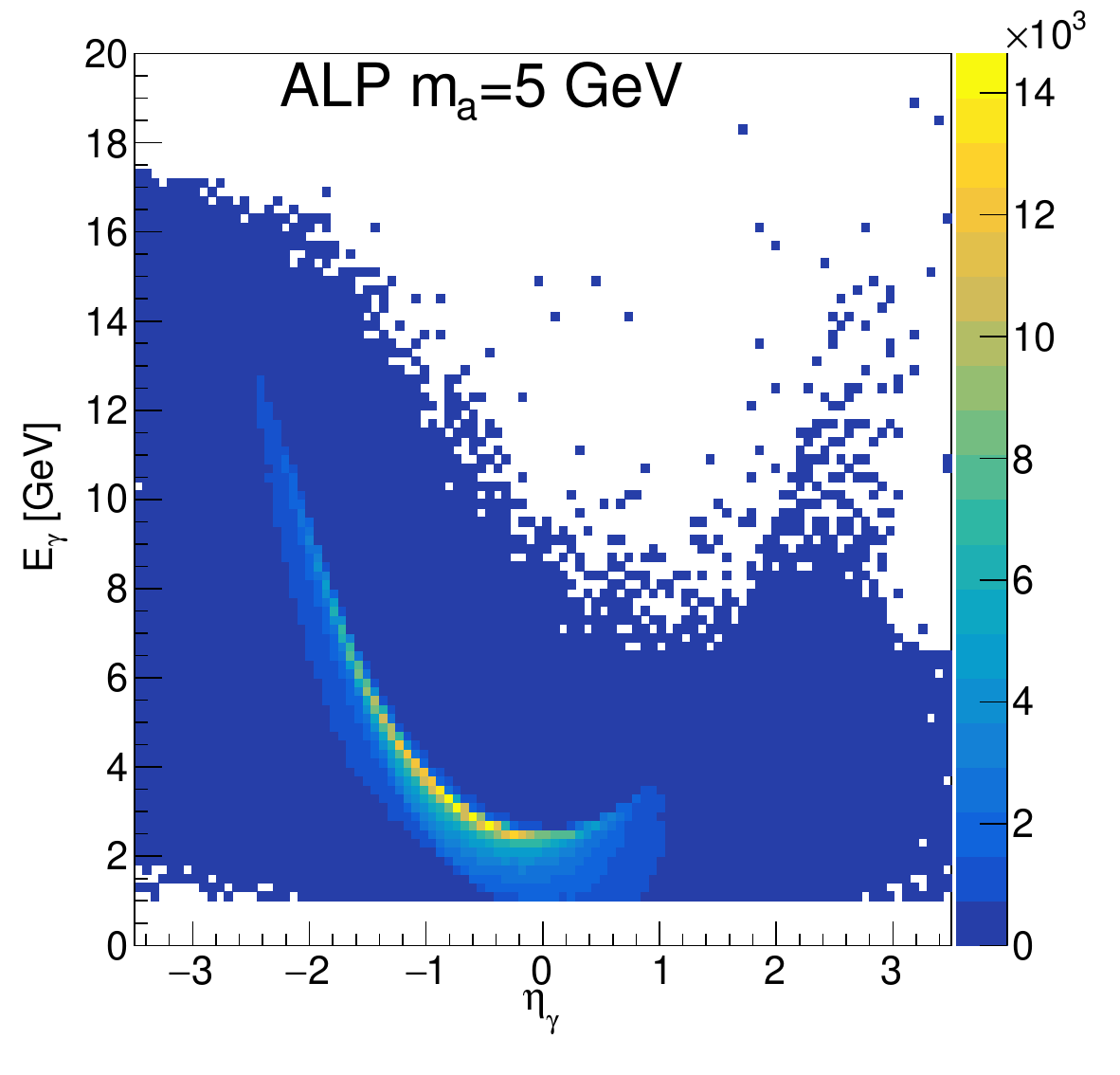}      
    \caption{Similar to Fig.~\ref{fig:dphi2pt}, but for the correlation between the photon pseudorapidity $\eta_\gamma$ and photon energy $E_{\gamma}$. 
    }
    \label{fig:eta2E}
\end{figure}
 
After the invariant mass and fiducial cuts, we compare the ALP signal with the double bremsstrahlung background in two distributions, $(\Delta\phi_{\gamma\gamma},p_T^{\gamma\gamma})$ in Fig.~\ref{fig:dphi2pt} and $(\eta_\gamma,E_\gamma)$ in Fig.~\ref{fig:eta2E}.
The $(\Delta\phi_{\gamma\gamma},p_T^{\gamma\gamma})$ correlation exhibits a prominent back-to-back component across the full ALP mass range, while an additional boosted component emerges at lower ALP masses. Turning to the $(\eta_\gamma,E_\gamma)$  correlation, we find that the ALP signal and the double bremsstrahlung background preferentially populate different regions of phase space.
These features motivate the use of multi-dimensional correlated cuts. We therefore use the BDT to discriminate between signal and background.

\begin{figure}
    \centering
    \includegraphics[width=0.49\textwidth]{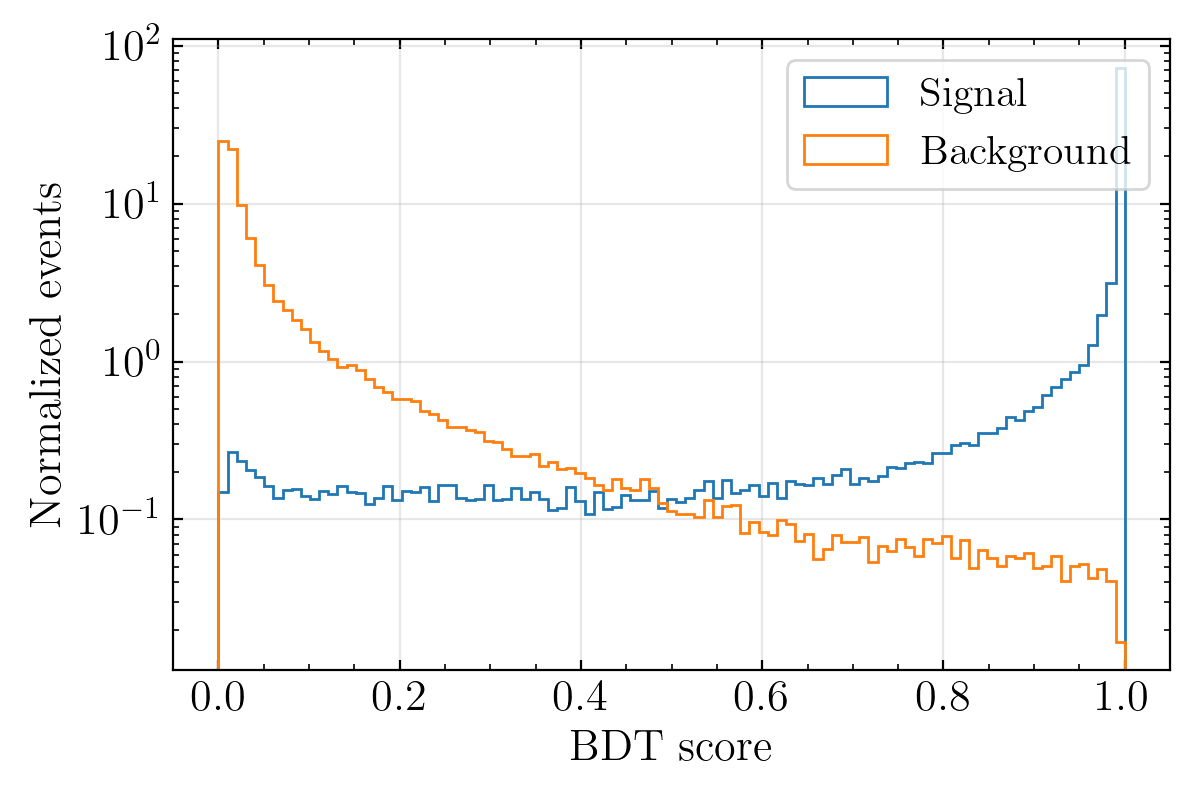}
    \includegraphics[width=0.49\linewidth]{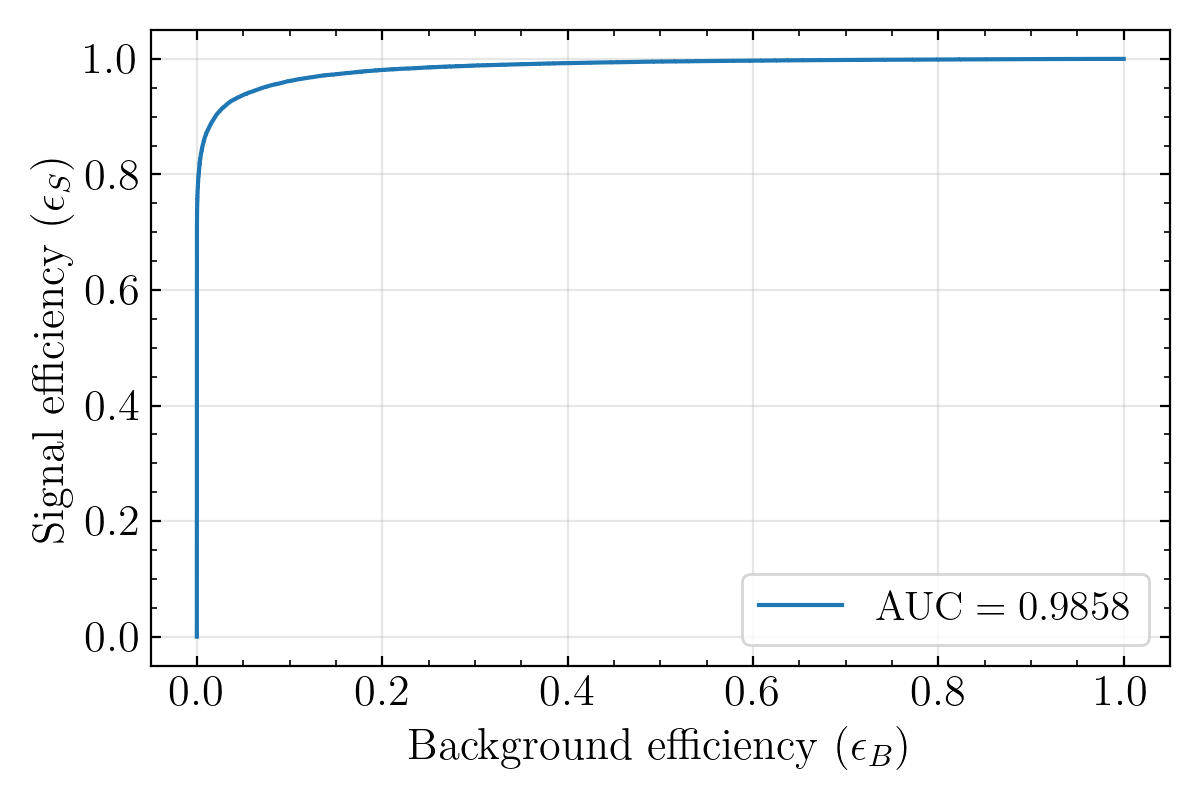}    
    \caption{Left: normalized BDT score distributions for the ALP signal and double bremsstrahlung background. Right: corresponding receiver operating characteristic (ROC) curve, shown for electron--lead collisions and $m_a = 1$ GeV. 
    }
    \label{fig:BDT}
\end{figure}

\begin{figure}
    \centering
    \includegraphics[width=0.49\linewidth]{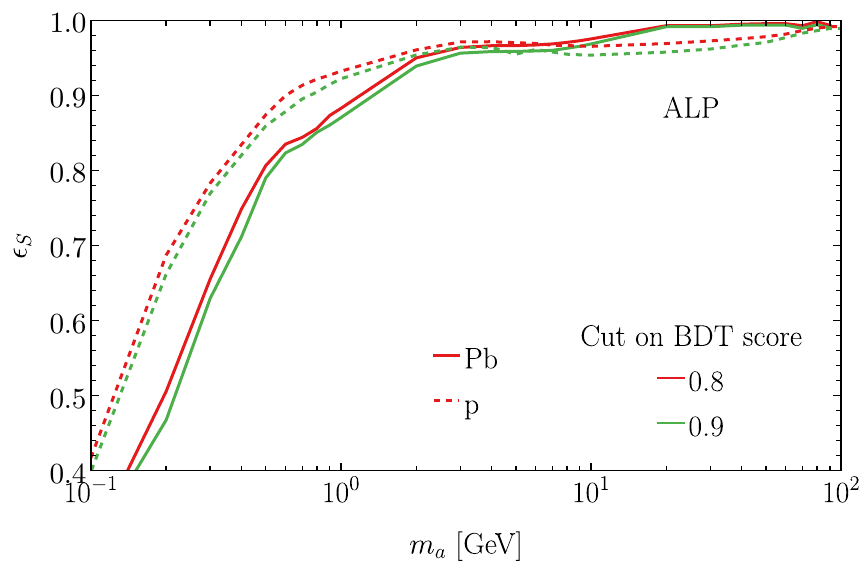}
    \includegraphics[width=0.49\textwidth]{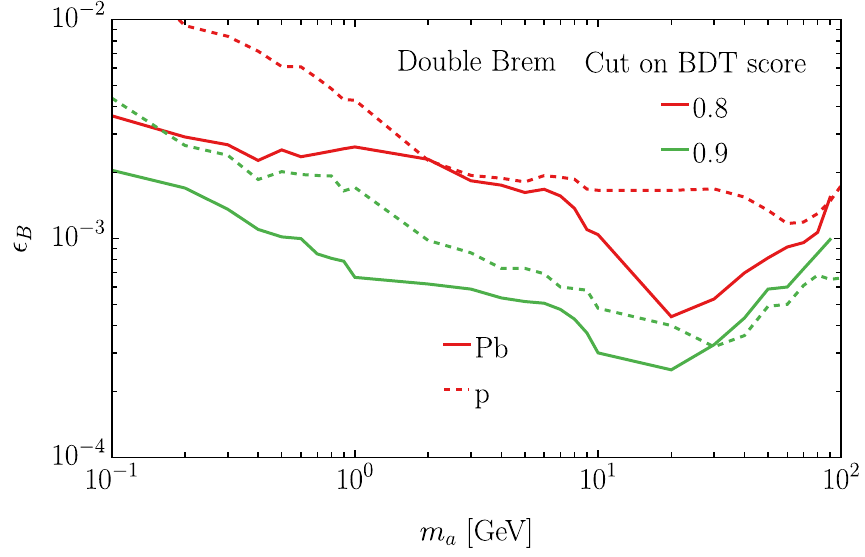}
    \caption{The dependence of the BDT score cut efficiency $\epsilon$ on ALP mass $m_a$ for the ALP signal (left) and double bremsstrahlung background (right), shown for BDT score cuts of 0.8 (red) and 0.9 (green) in electron--ion (solid) and electron--proton (dashed) collisions.
    }
    \label{fig:BDTcut}
\end{figure}

For each simulated ALP mass point and beam mode, we train a separate BDT with \texttt{XGBoost}~\cite{Chen_2016} on generator-level final-state kinematics. The training script uses a stratified 70:30 training and test split to calculate a test metric.
Figure~\ref{fig:BDT} shows the score distributions and receiver operating characteristic (ROC) curve for the $m_a=1~\GeV$ example. The area under the plotted ROC curve is 0.986.
Applying a BDT score cut of 0.8 or 0.9, we show in Fig.~\ref{fig:BDTcut} the resulting signal and background efficiencies as functions of ALP mass.\footnote{One could optimize this cut further. For comparison, more aggressive cuts at the level of 0.99 have been employed in FCC-ee studies~\cite{Amhis:2021cfy}.}
Figure~\ref{fig:ePbxs} compares the cross sections before and after the BDT selection. For the sensitivity projections we use a score threshold of 0.9 for both coherent electron--lead and elastic electron--proton scattering. We assign the LbL continuum the same BDT efficiency as the signal because their diphoton kinematics are similar after the mass-window selection. A narrower mass window would reduce this irreducible background.

Given the narrow width of the ALP, the production cross section can be factorized as
\begin{equation}
\label{eq:sig-ma-ga}
\sigma(m_a,g_{a\gamma\gamma})=g_{a\gamma\gamma}^2\sigma_{0}(m_a).
\end{equation}
For the benchmark model considered here, Eq.~(\ref{eq:Lag}), the ALP–photon coupling dominates, yielding $\mathcal{B}(a\to\gamma\gamma)=1$.
The function $\sigma_0(m_a)$ in Eq.~(\ref{eq:sig-ma-ga}) encodes the mass dependence of the production cross section while the ALP-photon coupling dependence factorizes. A representative benchmark cross section is shown in Fig.~\ref{fig:ePbxs}.

\begin{figure}
\centering
\includegraphics[width=0.49\textwidth]{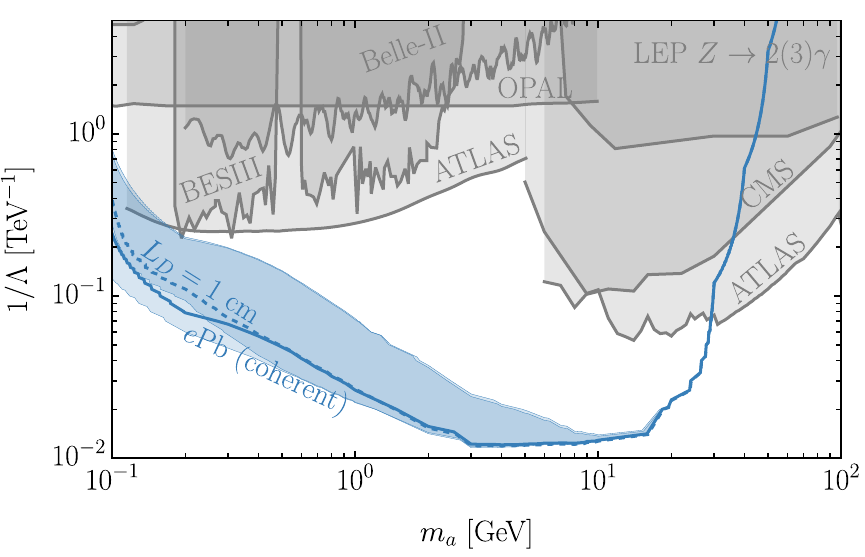}
\includegraphics[width=0.49\textwidth]{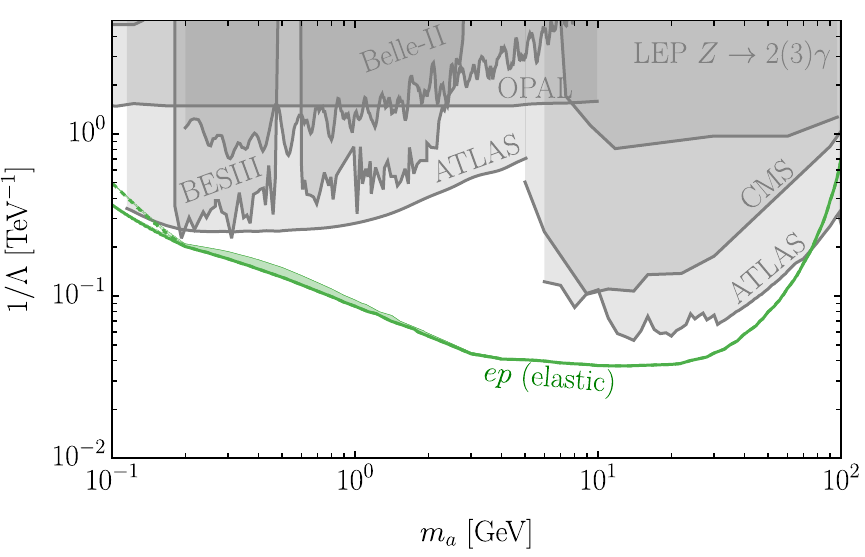}
\caption{Projected sensitivity to photon-coupled ALPs in coherent electron--lead scattering (left) and elastic electron--proton scattering (right) at the beam energies in Eqs.~(\ref{eq:eAbeam}) and (\ref{eq:epbeam}), respectively. The projections assume $10~\ifb$ per Pb nucleus for $e\mathrm{Pb}$ and $100~\ifb$ for $ep$.
The solid lines correspond to the baseline choice of systematic uncertainty, $\delta=0.1\%$, 
while the shaded envelope spans the range $\delta=0$ to $\delta=1$\%.
The dashed electron--lead curve uses the full-phase-space \texttt{Vegas} double bremsstrahlung prediction with the photon separation described in App.~\ref{app:MC4FF}.
The existing bounds are taken from Refs.~\cite{Belle-II:2020jti,OPAL:2002vhf,CMS:2018erd,ATLAS:2020hii,BESIII:2024hdv,Jaeckel:2015jla,Knapen:2026gid}.}
\label{fig:ePbsens}
\end{figure}

\begin{figure}
    \centering
    \includegraphics[width=0.49\textwidth]{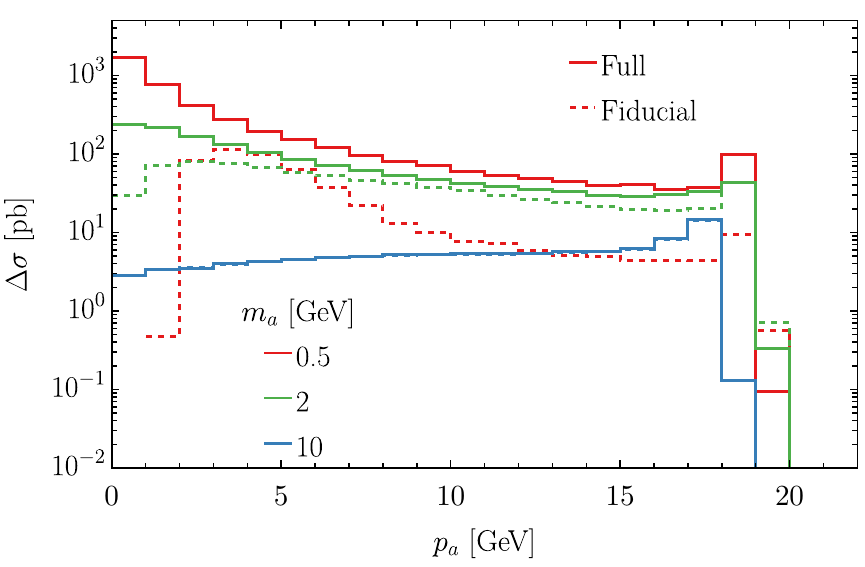}
    \includegraphics[width=0.49\textwidth]{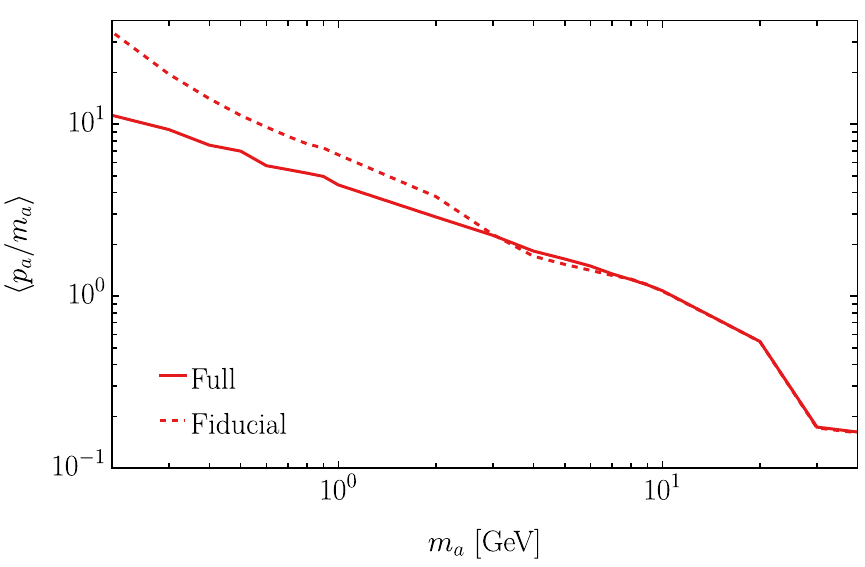}
    \caption{A few representative ALP three-momentum distributions (left) and the average momentum ratio as a function of the ALP mass (right). Here we fix the ALP-photon coupling $g_{a\gamma\gamma}=1/(4\Lambda)$ with $\Lambda=1~\TeV$.
    }
    \label{fig:pavg}
\end{figure}

To estimate the sensitivity of the EIC to photon-coupled ALPs, we adopt the significance measure~\cite{ParticleDataGroup:2022pth}
\begin{equation}\label{eq:sig}
\mathcal{S}=\frac{N_s}{\sqrt{N_s+N_b+\delta_s^2N_s^2+\delta_b^2N_b^2}},~~~~
N_{s(b)}=\varepsilon_{s(b)}\,\mathcal{L}\,\sigma_{s(b)},
\end{equation}
We define the projected reach by $\mathcal{S}=2$.
Here $N_{s(b)}$ denotes the number of signal (background) events and $\mathcal L$ the integrated luminosity. The cross sections $\sigma_{s(b)}$ include the fiducial and BDT selections. The additional factors $\varepsilon_{s(b)}\simeq70\%\,(100\%)$ describe the assumed signal and background acceptance of the invariant mass window.
We use $\delta=\delta_s=\delta_b=0.1\%$ as an illustrative benchmark for the fractional rate uncertainties in Fig.~\ref{fig:ePbsens}. We vary $\delta$ from 0 to $1\%$ to show how the projected reach depends on this assumption.
For comparison, we also display existing bounds on the photon-coupled ALP model from Belle II~\cite{Belle-II:2020jti}, BESIII~\cite{BESIII:2024hdv}, OPAL at LEP-II~\cite{OPAL:2002vhf}, CMS~\cite{CMS:2018erd}, and ATLAS~\cite{ATLAS:2020hii,Knapen:2026gid}, as well as the LEP $Z\to2(3)\gamma$ bounds from Ref.~\cite{Jaeckel:2015jla}.

In the low-mass and small-coupling regime, the ALP can become long-lived, as illustrated in Fig.~\ref{fig:decay}. 
Since our analysis targets prompt diphoton decays, the expected number of selected signal events is approximately
\begin{equation}
N_s=N_{s}^{(0)}\left[1-\exp{-L_D/(\langle\gamma\beta\rangle c\tau_a)}\right],
\end{equation}
where $L_D$ defines the maximum decay distance from the interaction point that is treated as prompt, $\langle\gamma\beta\rangle=\langle p_a\rangle/m_a$ denotes the average ALP boost, and $\tau_a$ is the proper ALP lifetime. 
In Fig.~\ref{fig:pavg} (left), we show the ALP three-momentum distribution for several representative masses before and after the fiducial cuts of Eq.~(\ref{eq:cutpho}). 
The corresponding dependence of the average boost $\langle p_a/m_a\rangle$ on $m_a$ is shown in Fig.~\ref{fig:pavg} (right). 
We use $L_D=1~\mathrm{cm}$ as an illustrative laboratory-frame cutoff to show how a finite prompt selection affects the projected reach. An experimental cutoff would depend on the resolution of the diphoton vertex reconstruction and the event selection.

\section{Incoherent and DIS channels}
\label{sec:inclusive}
In this section, we consider ALP production through incoherent scattering from individual nucleons and through
deep inelastic scattering (DIS) from partons. Unlike the coherent scattering discussed in the previous section, these processes probe the internal structure of the nucleus and nucleon, respectively. In the incoherent regime, the interaction 
resolves individual nucleons within the nucleus and is described by the corresponding nucleon electromagnetic 
form factors.  
As the photon virtuality $Q^2$ increases further, the interaction begins to probe the quark and gluon 
constituents of the nucleons, entering the DIS regime, where a partonic description in terms of collinear PDFs 
becomes appropriate. Both the incoherent and DIS contributions can be described using the corresponding nucleon collinear photon PDF.
Recent developments based on the LUXqed formalism~\cite{Manohar:2016nzj,Manohar:2017eqh} have determined the photon PDFs of both the proton~\cite{Xie:2021equ,Harland-Lang:2019pla,Cridge:2021pxm,Bertone:2017bme,NNPDF:2024djq} and neutron~\cite{Xie:2023qbn,Harland-Lang:2019pla,Cridge:2021pxm} with percent-level precision. 
Neglecting nuclear corrections, the quark and gluon PDFs of a nucleus $_{Z}^{A}X$ may be expressed in terms of the proton and neutron PDFs, 
\begin{equation}\label{eq:nPDF}
f_{i/A}=\frac{Z}{A}f_{i/p}+\frac{A-Z}{A}f_{i/n}, ~~~~ i=q,\bar{q},g,\gamma, 
\end{equation}
which reduces to the proton PDF for $A=Z=1$. Assuming isospin symmetry, the neutron PDFs are obtained from the proton PDFs through the interchange
\begin{equation}
\overset{(-)}{u}/p\leftrightarrow\overset{(-)}{d}/n,~~~~
\overset{(-)}{d}/p\leftrightarrow\overset{(-)}{u}/n.
\end{equation}
We take the remaining quark and gluon PDFs to be the same in the proton and neutron. For the neutron photon PDF we follow Ref.~\cite{Xie:2023qbn}. 

\begin{figure}
    \centering
    \includegraphics[width=0.49\textwidth]{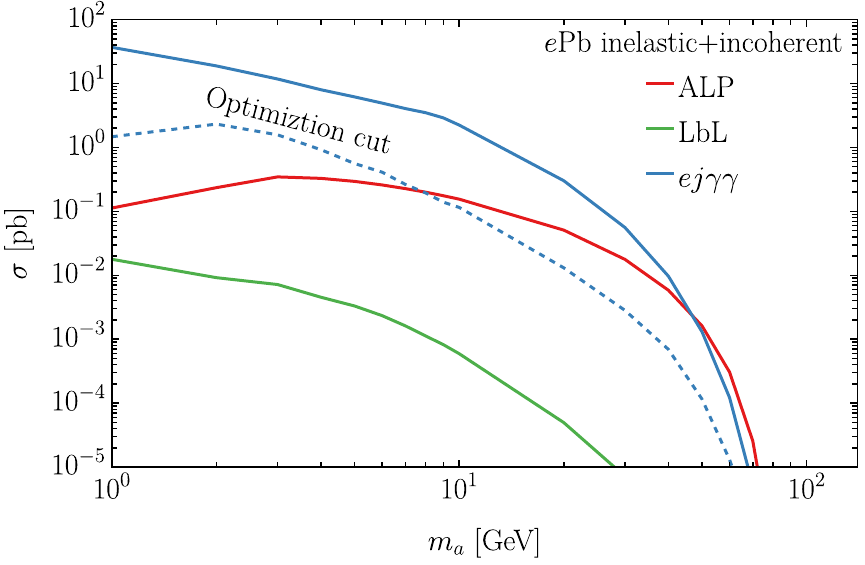}  
    \includegraphics[width=0.49\textwidth]{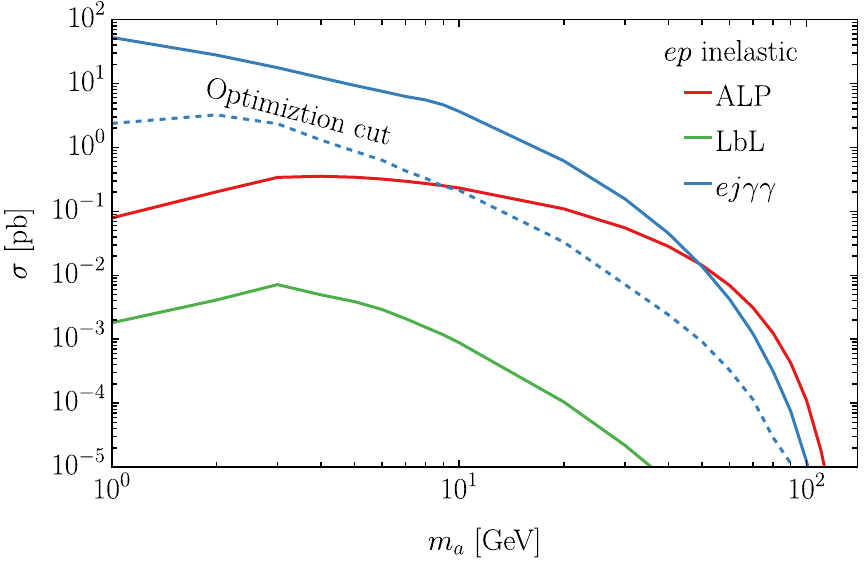}   
    \caption{Benchmark cross sections for the ALP signal, with $g_{a\gamma\gamma}=1/(4\Lambda)$ and $\Lambda=1~\TeV$, and SM background processes as a function of the ALP mass in electron--ion (left) and electron--proton (right) collisions at the EIC.  
    }
    \label{fig:EICine}
\end{figure}

With the same fiducial cuts in Eq.~(\ref{eq:cutpho}), we present the ALP signal cross section in comparison with backgrounds in Fig.~\ref{fig:EICine}. We use \texttt{MadGraph}~\cite{Alwall:2014hca,Frederix:2018nkq} for the main calculation and \texttt{Whizard}~\cite{Kilian:2007gr,Moretti:2001zz,Christensen:2010wz} as a cross-check. The collinear photon PDFs of the proton and neutron can be directly taken from Refs.~\cite{Xie:2021equ,Xie:2023qbn}. For electron--ion scattering, we find that the incoherent and DIS contributions to the rates are comparable. Further details about our treatments of these processes as well as comparisons of different approaches are provided in App.~\ref{app:collinear}.

\begin{figure}
    \centering
    \includegraphics[width=0.32\textwidth]{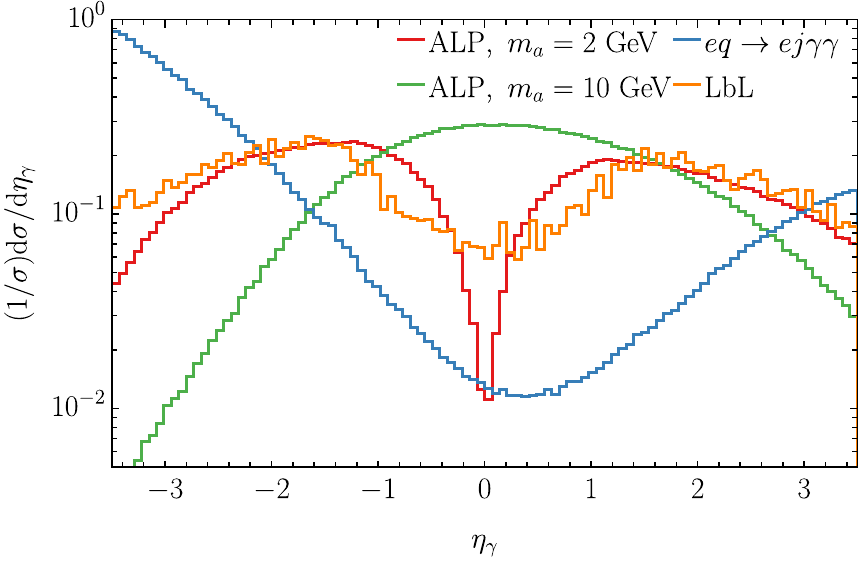}
    \includegraphics[width=0.32\textwidth]{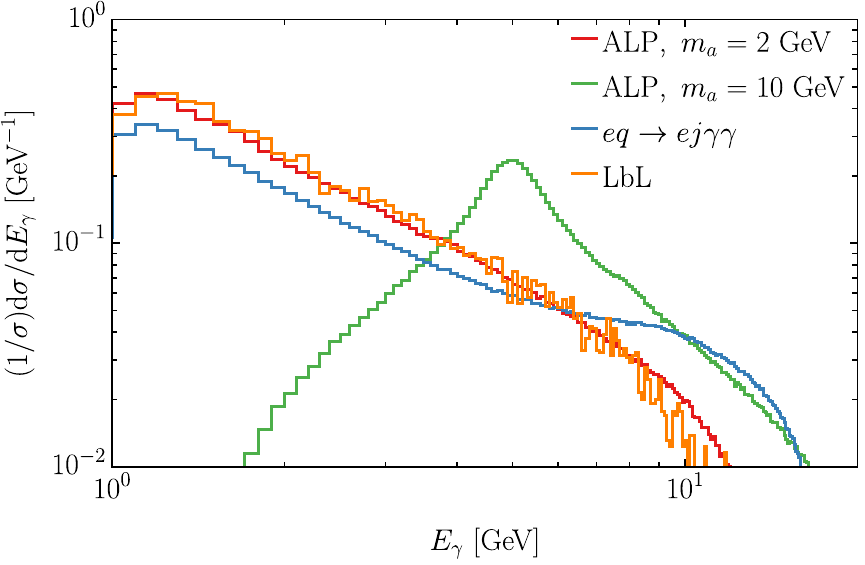}
    \includegraphics[width=0.32\textwidth]{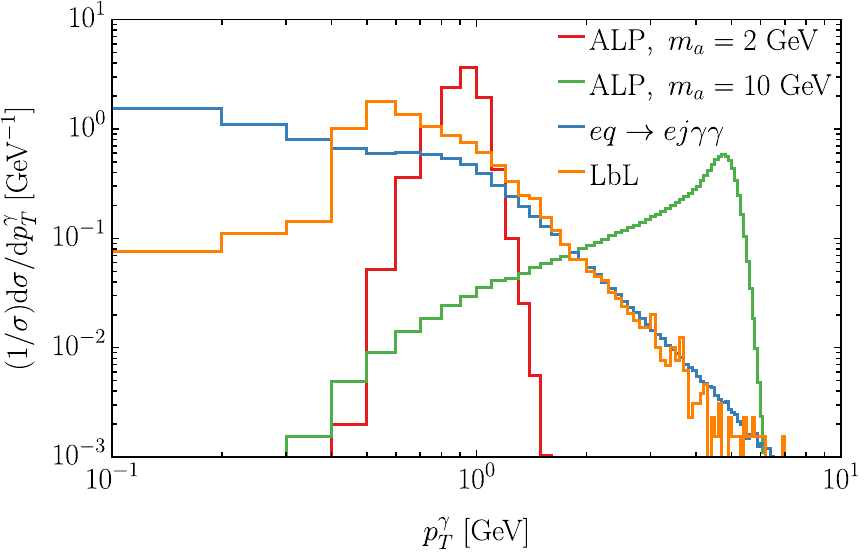}
    \includegraphics[width=0.32\textwidth]{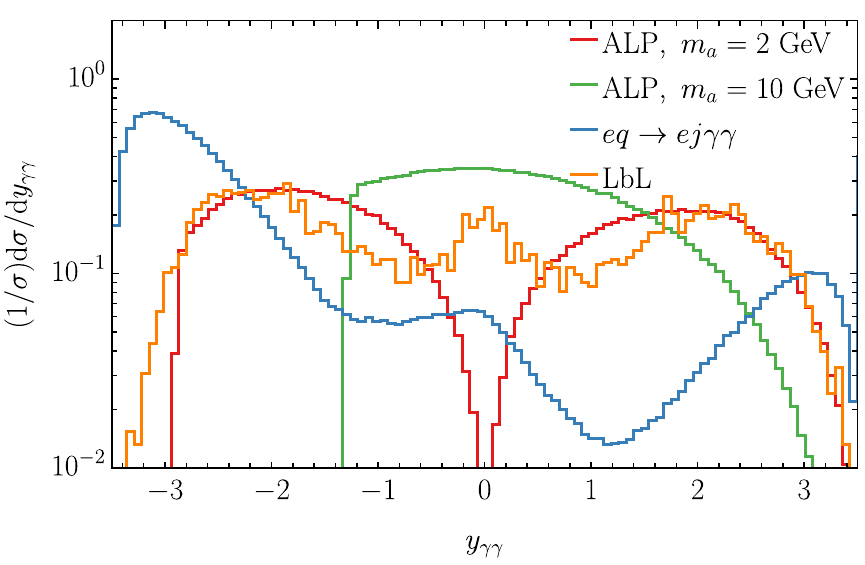}     
    \includegraphics[width=0.32\textwidth]{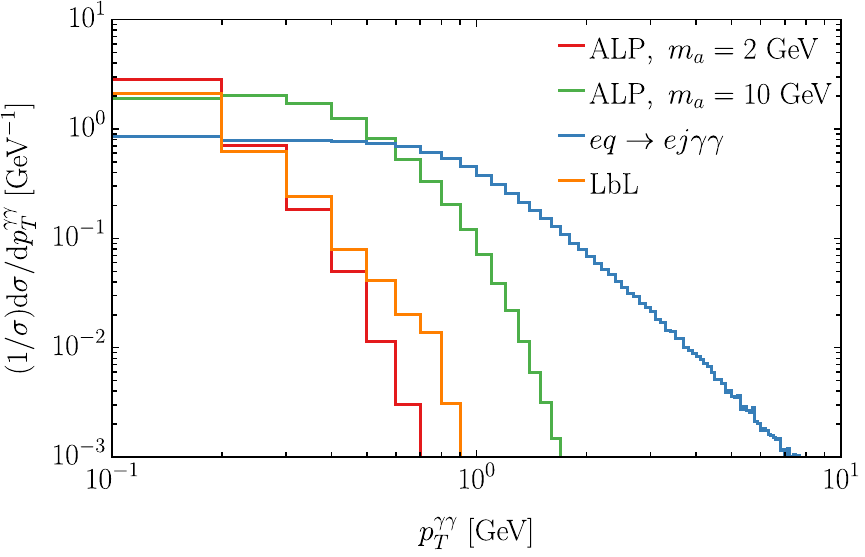}
    \includegraphics[width=0.32\textwidth]{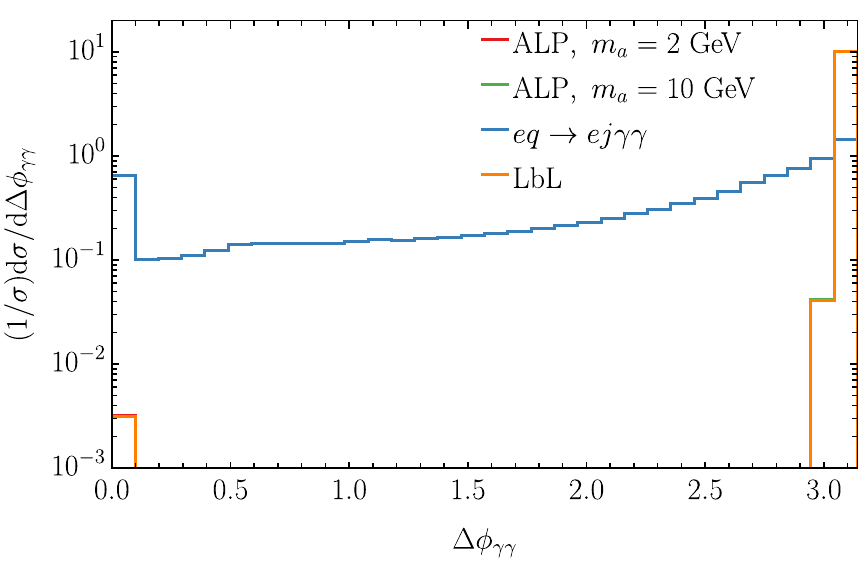}         
    \caption{Normalized distributions for the ALP signal, the DIS background, and LbL scattering in electron--proton collisions. We show photon pseudorapidity $\eta_\gamma$, energy $E_\gamma$, and transverse momentum $p_T^\gamma$, together with the photon-pair rapidity $y_{\gamma\gamma}$, transverse momentum $p_T^{\gamma\gamma}$, and azimuthal separation $\Delta\phi_{\gamma\gamma}$.
    }
    \label{fig:ephist}
\end{figure}

The double bremsstrahlung background, in which both photons are radiated from the electron line, is subdominant here and can in addition be suppressed by the requirement of hadronic activity at the primary vertex, so we do not consider it further.
The main SM background process in this case comes from the tree-level DIS photon pair production $eq\to ej\gamma\gamma$. We also consider the one-loop light-by-light scattering process, finding that it is always subdominant in comparison to the DIS background. 
Since perturbative QCD is under theoretical control only at sufficiently high energy scales, we restrict our analysis of inelastic scattering to the region $m_{\gamma\gamma}>1~\GeV$.
Figure~\ref{fig:ephist} compares the inelastic ALP signal, the DIS background, and LbL scattering for electron--proton collisions. 
We simulate signal and background events using the collinear photon PDF treatment discussed in App.~\ref{app:collinear}, and model detector smearing with \texttt{Delphes}~\cite{deFavereau:2013fsa}. As the smeared ALP diphoton invariant mass distributions are largely independent of the production channel, we adopt the invariant mass cuts and resolution in Fig.~\ref{fig:maa}. We also apply the fiducial cuts given in Eq.~(\ref{eq:cutpho}).
The electron--proton distributions in Fig.~\ref{fig:ephist} share several kinematic features with the coherent electron--ion distributions in Fig.~\ref{fig:kinALPvsLBL}.

Motivated by the observed features of the kinematic distributions, we carry out a cut-based analysis employing the following optimized selection criteria:
\begin{equation}\label{eq:opt}
p_T^{\gamma\gamma}<\max(0.5~\GeV,m_a/10), ~~~~
A_\phi=1-\Delta\phi_{\gamma\gamma}/\pi<0.01.
\end{equation}
Our requirement $A_\phi<0.01$ corresponds to $\pi-\Delta\phi_{\gamma\gamma}<0.01\pi\simeq0.031$. Ref.~\cite{Balkin:2023gya} used $|\pi-\Delta\phi_{\gamma\gamma}|<0.2$ to suppress neutral-pion pair production in its coherent search.
After applying the cuts in Eqs.~(\ref{eq:cutpho}) and (\ref{eq:opt}), together with the ALP mass-dependent invariant mass window cut extracted from Fig.~\ref{fig:maa}, the dominant DIS background is reduced by 1--2 orders of magnitude depending on the ALP mass, as shown in Fig.~\ref{fig:EICine}.

\begin{figure}
    \centering
    \includegraphics[width=0.49\textwidth]{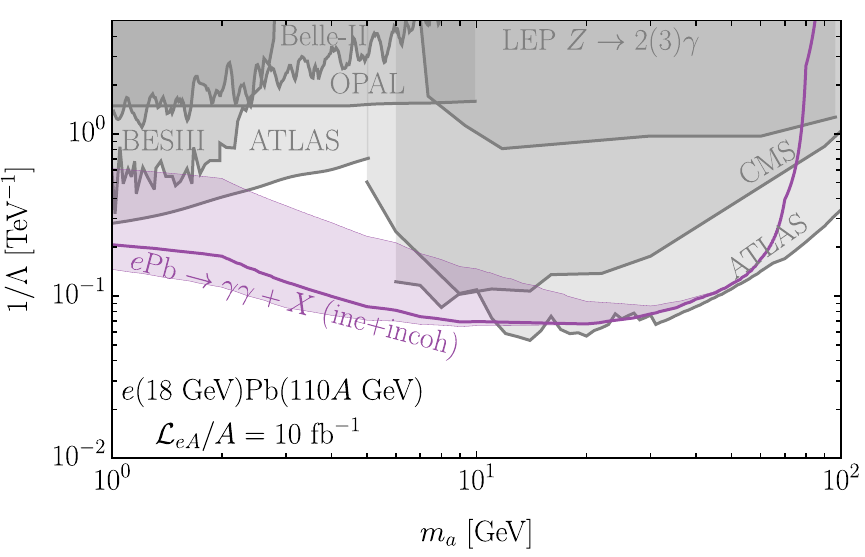}   
    \includegraphics[width=0.49\textwidth]{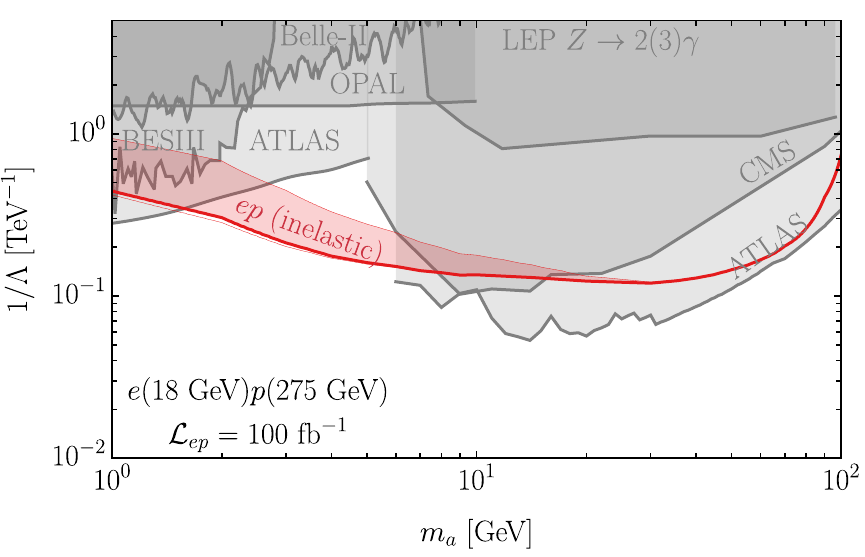}        
    \caption{Sensitivity of the EIC to photon-coupled ALPs produced through incoherent and deep inelastic scattering in electron--ion collisions (left) and through deep inelastic scattering in electron--proton collisions (right), shown in the $(m_a,\Lambda^{-1})$ plane. The projections assume $10~\ifb$ per Pb nucleus for $e\mathrm{Pb}$ and $100~\ifb$ for $ep$. The line and band conventions follow Fig.~\ref{fig:ePbsens}.
    }
    \label{fig:sensEICine}
\end{figure}

With these optimized cuts, the projected sensitivities are shown in Fig.~\ref{fig:sensEICine}. Although the incoherent and DIS channels are less sensitive than the coherent/elastic channels in both electron--ion and electron--proton collisions, shown in Fig.~\ref{fig:ePbsens}, they can still probe currently unconstrained parameter space for ALP masses in the range $1$--$10~\GeV$ and provide a complementary search strategy.

\section{Conclusions}
\label{sec:conclusions}

\begin{figure}
    \centering    
    \includegraphics{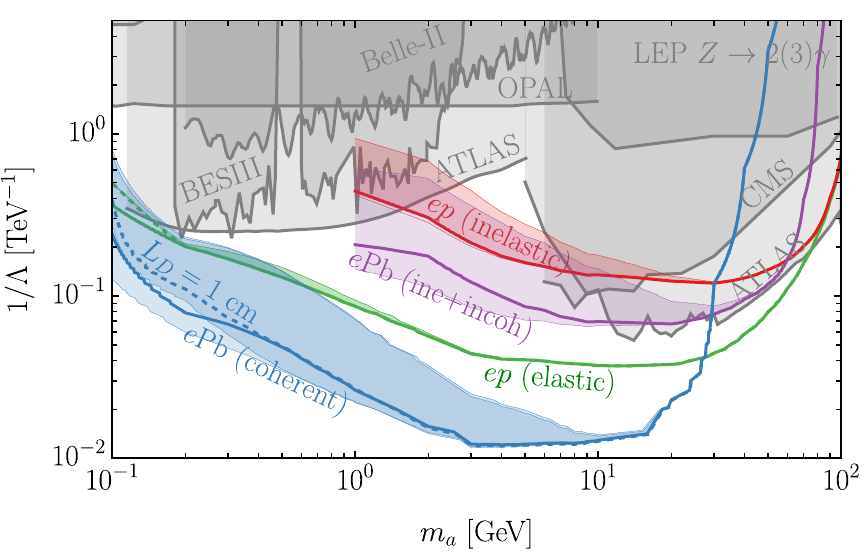}
    \caption{Summary of the projected EIC sensitivity to photon-coupled ALPs for $10~\ifb$ per Pb nucleus in $e\mathrm{Pb}$ and $100~\ifb$ in $ep$, compared with existing bounds~\cite{Belle-II:2020jti,OPAL:2002vhf,CMS:2018erd,ATLAS:2020hii,BESIII:2024hdv,Jaeckel:2015jla,Knapen:2026gid}. Details can be found in Figs.~\ref{fig:ePbsens} and \ref{fig:sensEICine}. 
     The dashed coherent electron--lead projection uses the double bremsstrahlung selection described in App.~\ref{app:MC4FF}.}
    \label{fig:combine}
\end{figure}

In this work, we have investigated the sensitivity of the future EIC to prompt photon-coupled ALPs in the $100~\MeV$--$100~\GeV$ mass range in both electron--ion and electron--proton collisions. We considered two broad classes of ALP production processes. In coherent electron--ion and elastic electron--proton scattering, the beam ion or proton remains intact, resulting in little hadronic activity at the primary vertex and enabling efficient suppression of inelastic backgrounds. 
The coherent nuclear channel further benefits from the characteristic $Z^2$ enhancement of the production rate. 
We have simulated the principal irreducible backgrounds, light-by-light scattering and double bremsstrahlung, and developed a BDT-based search strategy to optimize the ALP sensitivity. 
For the benchmark luminosities used here, coherent electron--lead scattering gives the strongest projected sensitivity for $m_a\lesssim 30~\GeV$. Elastic electron--proton scattering reaches smaller couplings at higher masses. We have also studied complementary inelastic production channels, including incoherent and DIS processes in electron--ion collisions and DIS in electron--proton collisions. Although these channels face larger DIS backgrounds and are generally less sensitive, they provide independent probes of currently unconstrained regions of photon-coupled ALP parameter space.  A summary of our projections is shown in Fig.~\ref{fig:combine}.

As a byproduct of our study, we have examined several approaches to describing photon-initiated scattering from composite nuclei and protons. Their composite electromagnetic structure can be incorporated either through form factors, which retain the full scattering kinematics, or through photon PDFs within the collinear factorization framework. For the latter, we have interfaced the photon PDFs with general-purpose Monte Carlo generators and expect that they will be useful for future phenomenological studies of photon-initiated processes involving nuclear or proton beams.

Several directions remain open for future work. 
It would be valuable to investigate the sensitivity of the EIC to 
ALPs with more general couplings to gauge bosons and fermions, and to extend the analysis to other ion species, for which the projected reach depends on both the $Z^2$ enhancement of the coherent photon flux and the achievable integrated luminosity. On the experimental side, a quantitative treatment of the reducible backgrounds, in particular $\pi^0$ and $\eta$ decays~(see also Ref.~\cite{Balkin:2023gya}) and photon misidentification in the low diphoton mass region, together with a realistic assessment of the exclusivity requirements used to tag the intact ion or proton, will be needed to consolidate the projections presented here. 

\begin{acknowledgments}
We would like to thank Brian Batell, Joshua Isaacson, Toni M\"akel\"a, Kirtimaan Mohan, and Bei Zhou for helpful discussions.
M. Leys received no external funding for this work.
The work of K. Xie at MSU is supported by the U.S. National Science Foundation under Grants No.~PHY-2310291 and PHY-2310497.
His work at SJTU is also supported by the National Natural Science Foundation of China and by the State Key Laboratory of Dark Matter Physics.
This work was performed in part at the Aspen Center for Physics, which is supported by National Science Foundation grant PHY-2210452.
\end{acknowledgments}

\section*{Data availability}
This study uses simulated events. The Monte Carlo implementation for coherent scattering with nuclear form factors as well as the coherent photon distribution grids are described in Appendix~\ref{app:collinear} are available in the public \href{https://github.com/kepingxie/MC4FFs}{GitHub} repository~\cite{GitHub}.
\appendix

\section{Monte Carlo integrations with nuclear form factors}
\label{app:MC4FF}

Coherent/elastic ALP production and its subsequent decay to photons at the EIC, $e+A/p\to e+A/p+(a\to\gamma\gamma)$ is a $2\to4$ scattering process, as shown in Fig.~\ref{feyn:alp}. The signal process can be reliably simulated with an adapted version of the \texttt{SuperChic} event generator. The major backgrounds come from the LbL and double bremsstrahlung processes, as depicted in Figs.~\ref{feyn:box} and \ref{feyn:doub-brem}. 
Similar to the ALP signal, the LbL background, which is also initiated by two photons, can be simulated using \texttt{SuperChic}.
In contrast, there is currently no dedicated event generator for the double bremsstrahlung process that consistently accounts for the nuclear form factor. We therefore develop three independent implementations based on \texttt{MadGraph}, \texttt{Whizard}, and a custom Monte Carlo integration using \texttt{Vegas}.

\begin{figure}
    \centering
    \includegraphics[width=0.49\linewidth]{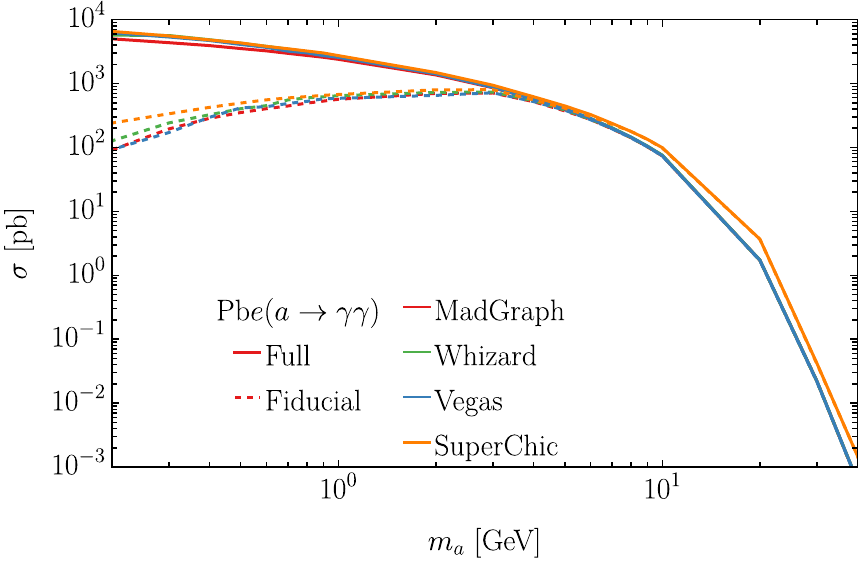}
    \includegraphics[width=0.49\textwidth]{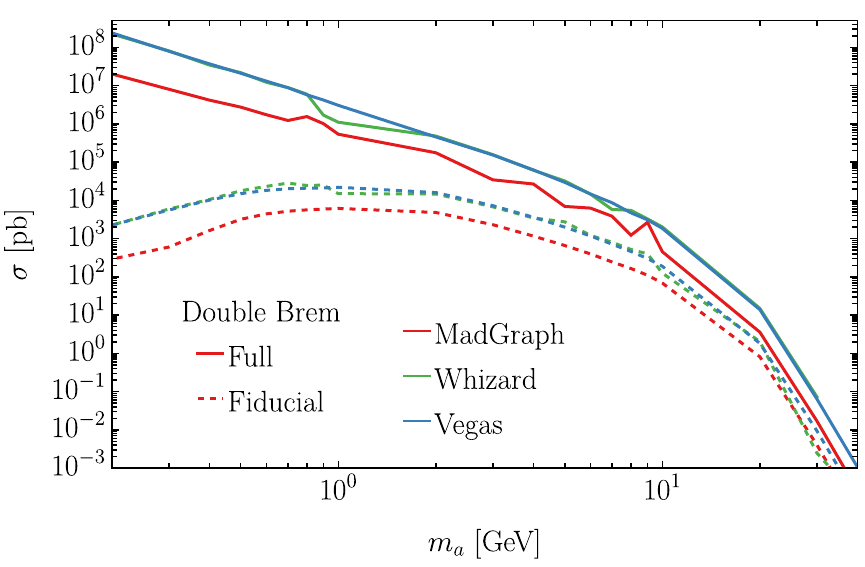}
    \caption{Vegas integration for the ALP production (left) and double bremsstrahlung (right), in comparison with the MadGraph, Whizard, and SuperChic generators. Here we fix the ALP-photon coupling $g_{a\gamma\gamma}=1/(4\Lambda)$ with $\Lambda=1~\TeV$.}
    \label{fig:Vegas}
\end{figure}

We model the nucleus as a stable spin-zero particle $A$ with electric charge $+Ze$, whose electromagnetic interaction is described by the nuclear form factor $F(Q^2)$, i.e., 
 \begin{equation} 
iV^\mu(p,p')=iZe F(Q^2)(p+p')^\mu, 
\end{equation}
with $q^\mu = (p-p')^\mu$ and $Q^2 = -q^2$.
This allows the process $A e \rightarrow A e \gamma \gamma$ to be implemented straightforwardly in general-purpose event generators such as \texttt{MadGraph} and \texttt{Whizard}.
The nuclear form factor multiplies the matrix element for a pointlike nucleus. The cross section is
\begin{equation}
\sigma=\frac{1}{2!\,2\lambda^{1/2}(s,m_A^2,m_e^2)}
\int\dd\Phi^{(4)}\,\overline{\big|\calM(Ae\to Ae\gamma\gamma)F(Q^2)\big|^2}.
\end{equation}
Here $s$ is the squared center-of-mass energy, $m_A$ and $m_e$ are the incident masses, and $\lambda(a,b,c)=(a-b-c)^2-4bc$ is the Källén function. The overline denotes the sum over final spins and the average over initial spins. The factor $1/2!$ accounts for the two identical photons when integrating over their labeled momenta.
During phase-space integration, \texttt{MadGraph} and \texttt{Whizard} incorporate the nuclear form factor by reweighting each point with $|F(Q^2)|^2$.
The results for  ALP production and the double bremsstrahlung background for the various methods are shown in Fig.~\ref{fig:Vegas}. 

For ALP production, \texttt{SuperChic} serves as the benchmark against which the other implementations are compared. Over the full phase space, the reweighted \texttt{MadGraph} and \texttt{Whizard} results are in good agreement with \texttt{SuperChic}. Modest differences appear in the fiducial cross section defined in Eq.~(\ref{eq:cutpho}), particularly in the low-mass region, where the restrictive phase space cuts lead to a reduced Monte Carlo sampling efficiency. 

The \texttt{MadGraph} and \texttt{Whizard} predictions for double bremsstrahlung differ in Fig.~\ref{fig:Vegas} (right). We use an independent Monte Carlo integration based on the \texttt{Vegas} algorithm in the \texttt{Cuba} library~\cite{Hahn:2004fe} to investigate this discrepancy.
The matrix element is generated using the standalone output of \texttt{MadGraph} for
\begin{equation}
A(p_1,m_1)+e(p_2,m_2)\to A(p_3,m_3)+e(p_4,m_4)+\gamma(p_5,0)+\gamma(p_6,0) \, ,
\end{equation}
where $m_i$ denotes the corresponding mass. The four-body phase-space measure can be generated recursively as
\begin{equation}
\begin{aligned}
\mathrm{d}\Phi^{(4)}=
&\frac{\mathrm{d}s_{456}}{2\pi}\,
\frac{1}{8\pi}\,
\frac{\lambda^{1/2}\!\left(s,m_3^2,s_{456}\right)}{s}\frac{\mathrm{d}\Omega_3}{4\pi}\\
&\times\frac{\mathrm{d}s_{56}}{2\pi}\,
\frac{1}{8\pi}\,
\frac{\lambda^{1/2}\!\left(s_{456},m_4^2,s_{56}\right)}{s_{456}}\,
\frac{\mathrm{d}\Omega_4}{4\pi}
\frac{1}{8\pi}\frac{\lambda^{1/2}\!\left(s_{56},m_5^2,m_6^2\right)}{s_{56}}\,
\frac{\mathrm{d}\Omega_5}{4\pi} \, ,
\end{aligned}
\end{equation}
where 
\begin{equation}
s_{456}=(p_4+p_5+p_6)^2,~~~~s_{56}=(p_5+p_6)^2.
\end{equation}
Here $\Omega_{3,4,5}$ denote the angles of $p_{3,4,5}$ in the corresponding center-of-mass frames. The kinematic integration ranges before cuts are
\begin{align*}
(m_4+m_5+m_6)^2&\leq s_{456}\leq(\sqrt{s}-m_3)^2,\\
(m_5+m_6)^2&\leq s_{56}\leq(\sqrt{s_{456}}-m_4)^2.
\end{align*}
Particles 5 and 6 are photons, so the diphoton mass window is applied to $\sqrt{s_{56}}$. For ALP production, we sample the Breit-Wigner peak by changing variables via $s_{56}=m_a^2+m_a\Gamma_a\tan\vartheta$, which gives
\begin{equation}
\frac{\dd s_{56}}{(s_{56}-m_a^2)^2+m_a^2\Gamma_a^2}=\frac{\dd\vartheta}{m_a\Gamma_a}.
\end{equation}
In the center-of-mass frame, the initial momenta are
\begin{equation}
p_1=(E_1,0,0,p),~p_2=(E_2,0,0,-p) \, ,
\end{equation}
while the final-state momentum for $A$ can be written as
\begin{equation}
p_3=(E_3,p_3\sin\theta\cos\phi,p_3\sin\theta\sin\phi,p_3\cos\theta) \, .
\end{equation}
The photon virtuality is then
\begin{equation}
Q^2=-(p_1-p_3)^2=-m_1^2-m_3^2+2(E_1E_3-pp_3\cos\theta) \, ,
\end{equation}
which gives $\dd\cos\theta=-\dd Q^2/(2pp_3)$.
The Helm form factor used in the integration contains an exponential factor $\exp(-Q^2\rho^2/2)$, where $\rho=0.9~\mathrm{fm}$ is the Gaussian surface thickness parameter defined in App.~\ref{app:collinear}. We change variables to $y=\exp(-Q^2\rho^2)$, so that $\dd Q^2=-e^{Q^2\rho^2}\dd y/\rho^2$. In the squared form factor, the exponential cancels against the absolute Jacobian,
\begin{equation}
e^{-Q^2\rho^2}\left|\dd\cos\theta\right|=\frac{|\dd y|}{2pp_3\rho^2}.
\end{equation}
This transformation improves the sampling of the small-$Q^2$ region. The remaining form-factor dependence stays in the integrand.
In Fig.~\ref{fig:Vegas} (right), \texttt{Whizard} agrees more closely with \texttt{Vegas} than \texttt{MadGraph} does across much of the mass range. This \texttt{Vegas} double bremsstrahlung sample applies $(\Delta\eta)^2+(\Delta\phi)^2>0.4$ to the two photons, whose rapidities equal their pseudorapidities. The same squared-distance threshold applies to each electron--photon pair, using the outgoing electron rapidity. The minimum photon--photon separation is $\Delta R_{\gamma\gamma}>\sqrt{0.4}\simeq0.63$. The nominal threshold in Eq.~(\ref{eq:cutpho}) is $0.4$.

We also provide our \texttt{Vegas} code through the \href{https://github.com/kepingxie/MC4FFs}{GitHub} repository~\cite{GitHub}, as it may be useful for similar nuclear form-factor integrations in other physics applications.

\section{Collinear photon approximation}
\label{app:collinear}

In this appendix, we discuss the collinear photon approximation for coherent electron--ion scattering, incoherent processes involving scattering with constituent nucleons, and elastic electron--proton scattering, 
comparing it with the exact four-body phase-space calculations used throughout this work. After validating this approximation, we adopt it to determine the coherent and incoherent contributions to ALP production.

In the spirit of the equivalent photon approximation (EPA)~\cite{Fermi:1924tc,vonWeizsacker:1934nji,Williams:1935dka,Budnev:1975poe}, the LUXqed formalism~\cite{Manohar:2016nzj,Manohar:2017eqh} determines the nucleon photon content precisely in terms of the corresponding structure functions.
The elastic photon PDF of the proton can be obtained through the electric and magnetic Sachs form factors, $G_{E,M}$ as 
\begin{equation}\label{eq:LUX0}
\begin{aligned}
xf_\gamma^{\rm el}(x,\mu^2)=\frac{1}{2\pi\alpha(\mu^2)}
\int_{\frac{x^2m^2}{1-x}}^{\infty}\frac{\dd Q^2}{Q^2}\alpha^2(Q^2)
\bigg[&\left(1-\frac{x^2m^2}{Q^2(1-x)}\right)\frac{2(1-x)G^2_E(Q^2)}{1+\tau}\\
+&\left(2-2x+x^2+\frac{2x^2m^2}{Q^2}\right)\frac{G_M^2(Q^2)\tau}{1+\tau}\bigg],
\end{aligned}
\end{equation}
where $\tau=Q^2/4m^2$ with $m$ the proton mass. With a reparameterization of the electric and magnetic form factors~\cite{Budnev:1975poe,Harland-Lang:2018iur}
\begin{equation}\label{eq:FEFM}
F_E(Q^2)=\frac{G_E^2(Q^2)+\tau G_M^2(Q^2)}{1+\tau},~~~~
F_M(Q^2)=G_M^2(Q^2),
\end{equation}
the LUXqed elastic photon PDF becomes
\begin{equation}\label{eq:LUX}
xf_\gamma^{\el}(x,\mu^2)=\frac{1}{\pi\alpha(\mu^2)}\int_{\frac{x^2m^2}{1-x}}^{\infty}
\frac{\dd Q^2}{Q^2}\alpha^2(Q^2)
\left[\left(1-x-\frac{x^2m^2}{Q^2}\right)F_E(Q^2)+\frac{x^2}{2}F_M(Q^2)\right].
\end{equation}
The coefficients of $\delta(1-x_{\mathrm{Bj}})$ in the elastic structure functions are~\cite{Manohar:2017eqh,Ricco:1998yr}
\begin{equation}
F_2^{\rm el}(Q^2)=F_E(Q^2),~~~~F_L^{\rm el}(Q^2)=F_E(Q^2)(1+1/\tau)~-F_M(Q^2)=G_E^2(Q^2)/\tau.
\end{equation}
The expression in square brackets is the original proton EPA kernel~\cite{Budnev:1975poe,Harland-Lang:2018iur,Harland-Lang:2020veo}. In the elastic LUXqed expression, the $Q^2$ integration extends to infinity~\cite{Manohar:2017eqh}.

\begin{figure}
\centering
\includegraphics[width=0.49\textwidth]{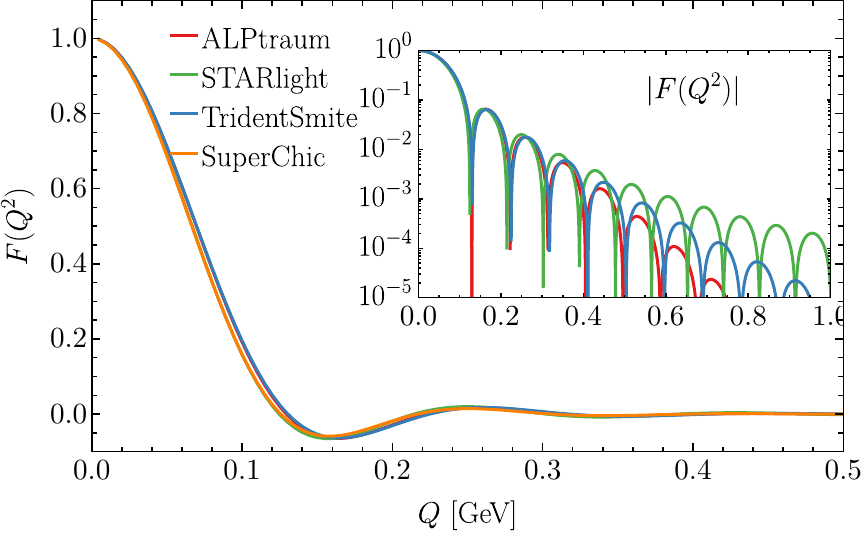}
\includegraphics[width=0.49\linewidth]{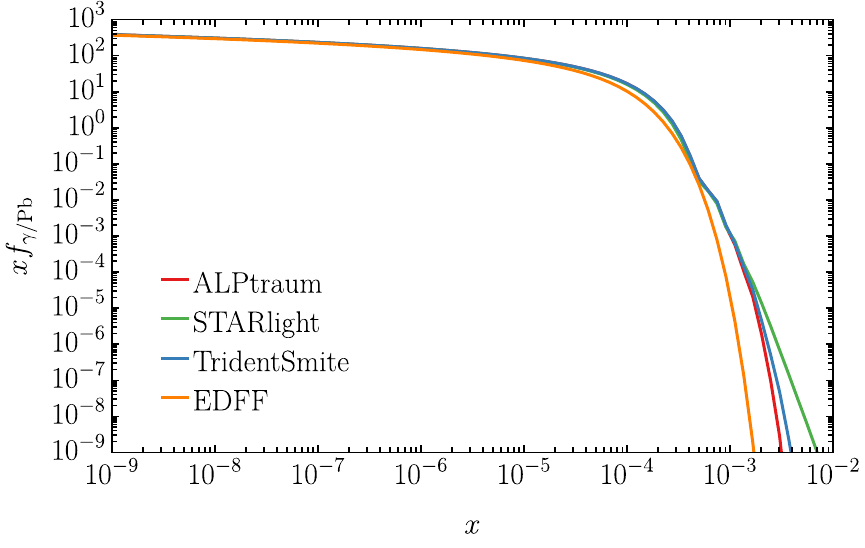}
\caption{Comparison of the $_{~82}^{208}$Pb form factors (left) and the corresponding coherent PDF (right), with parameterizations from \texttt{ALPtraum}~\cite{Dobrich:2015jyk}, \texttt{STARlight}~\cite{Klein:2016yzr}, \texttt{TridentSmite}~\cite{Ballett:2018uuc} and \texttt{SuperChic}~\cite{Harland-Lang:2018iur}, and electric dipole form factor (EDFF) in \texttt{MadGraph gamma-UPC}~\cite{Shao:2022cly}.}
\label{fig:FFxph}
\end{figure}

The proton electromagnetic form factors are approximated by the standard dipole form~\cite{Rosenbluth:1950yq,RevModPhys.30.482}
\begin{equation}
G_E(Q^2)=\frac{G_M(Q^2)}{\mu_p}=\frac{1}{(1+Q^2/\Lambda_{\mathrm{dip}}^2)^2},
\end{equation}
where $\mu_p=2.793$ is the proton magnetic moment~\cite{ParticleDataGroup:2022pth} and $\Lambda_{\mathrm{dip}}^2=0.71~\GeV^2$.
The electric nuclear structure function may be written as 
\begin{equation}\label{eq:FEA}
F_E^A(Q^2)=Z^2 F^2(Q^2),
\end{equation}
which gives the coherent $Z^2$ enhancement. The magnetic term $F_M^A$ vanishes for the spin-zero nucleus considered here.
In \texttt{SuperChic}~\cite{Harland-Lang:2018iur,Harland-Lang:2020veo}, the form factor $F(Q^2)$ is determined through the Fourier transform of the proton charge density distribution,
\begin{equation}
F(Q^2)=\frac{F_p(Q^2)G_E(Q^2)}{Z},~~~~F_p(Q^2=|\vec{q}|^2)=\int\dd^3r \, e^{i\vec{q}\cdot\vec{r}}\rho_p(r).
\end{equation}
The proton charge density is modeled by the Woods-Saxon distribution~\cite{Woods:1954zz}
\begin{equation}
\rho_{p}(r)=\frac{\rho_{0}}{1+\exp[(r-R)/d]},
\end{equation}
with parameters~\cite{Chamon:2002mx} 
\begin{equation}
R=(1.31A^{1/3}-0.84)~\textrm{fm}, ~~~~d=0.55~\textrm{fm},
\end{equation}
and normalization $\rho_0$ fixed by $\int\dd^3r\rho_p(r)=Z$, so that $F(0)=1$. 
A similar approach with slightly different nuclear parameters is employed in  Refs.~\cite{Altmannshofer:2019zhy,Altmannshofer:2024hqd}.
In Fig.~\ref{fig:FFxph} (left), we show the numerical behavior of $F(Q^2)$ for the $_{~82}^{208}$Pb nucleus. 
We see that $F(Q^2)$ falls rapidly with increasing $Q$ and becomes negligible for $Q\gtrsim 0.5~\GeV$. Consequently, momentum transfers in this region contribute negligibly to the coherent photon content.

Several alternative parameterizations of the nuclear form factor have been implemented in existing codes.
In \texttt{ALPtraum}~\cite{Dobrich:2015jyk}, the Helm form factor~\cite{Helm:1956zz} is adopted,
\begin{equation}
F(Q^2)=\frac{3j_1(QR_1)}{QR_1}\exp[-\frac{(Q\rho)^2}{2}],
\end{equation}
where $j_1$ is the first spherical Bessel function and the radius $R_1$ is parameterized as~\cite{Lewin:1995rx}
\begin{equation}
R_1=\sqrt{\left[(1.23A^{1/3}-0.60)\,\mathrm{fm}\right]^2+\frac{7}{3}\pi^2 a_{\mathrm{H}}^2-5\rho^2}.
\end{equation}
Here $a_{\mathrm{H}}=0.52~\mathrm{fm}$ and $\rho=0.90~\mathrm{fm}$.
We note that this form factor was adopted in Ref.~\cite{Balkin:2023gya}. 
In \texttt{STARlight}~\cite{Klein:1999qj,Klein:2016yzr}, the nuclear form factor is instead modeled using an approximate analytic expression obtained by convoluting a hard-sphere density with a Yukawa potential: 
\begin{equation}
F(Q^2)=\frac{4\pi\rho_0}{ZQ^3}\left[\sin(QR_A)-QR_A\cos(QR_A)\right]\left[\frac{1}{1+a^2Q^2}\right],
\end{equation}
where $a=0.7~\textrm{fm}$ and $R_A\simeq1.2A^{1/3}~\textrm{fm}$~\cite{Krane:1987ky}. As another example, the neutrino generator \texttt{TridentSmite}~\cite{Ballett:2018uuc} uses a symmetrized Fermi function~\cite{Anni:1994ey},
\begin{equation}
F(Q^2)=\frac{3\pi a}{r_0^2+\pi^2a^2}\frac{\pi a\coth(\pi Qa)\sin(Qr_0)-r_0\cos(Qr_0)}{Qr_0\sinh(\pi Qa)},
\end{equation}
where $r_0=1.126A^{1/3}$~fm and $a=0.523$~fm. 
In Fig.~\ref{fig:FFxph} (left), we compare these form factors with the one employed in \texttt{SuperChic}, finding good overall agreement. 

Substituting the analytical forms of \texttt{ALPtraum}, \texttt{STARlight}, and \texttt{TridentSmite} into the elastic structure functions in Eq.~(\ref{eq:FEA}), we obtain the collinear coherent photon PDF with the LUXqed formalism in Eq.~(\ref{eq:LUX}). 
The resulting distributions are shown in Fig.~\ref{fig:FFxph} (right).
We observe that the different form-factor parameterizations yield very similar photon PDFs at small $x$, with only modest differences appearing for $x\gtrsim 10^{-3}$. In the latter region, however, the photon PDF is already strongly suppressed, and its contribution is expected to be negligible.
We also show the photon PDF derived from the electric dipole form factor (EDFF) implemented in the \texttt{MadGraph} \texttt{gamma-UPC} package~\cite{Shao:2022cly}, which is likewise in good agreement with the other results.

\begin{figure}
\includegraphics[width=0.49\textwidth]{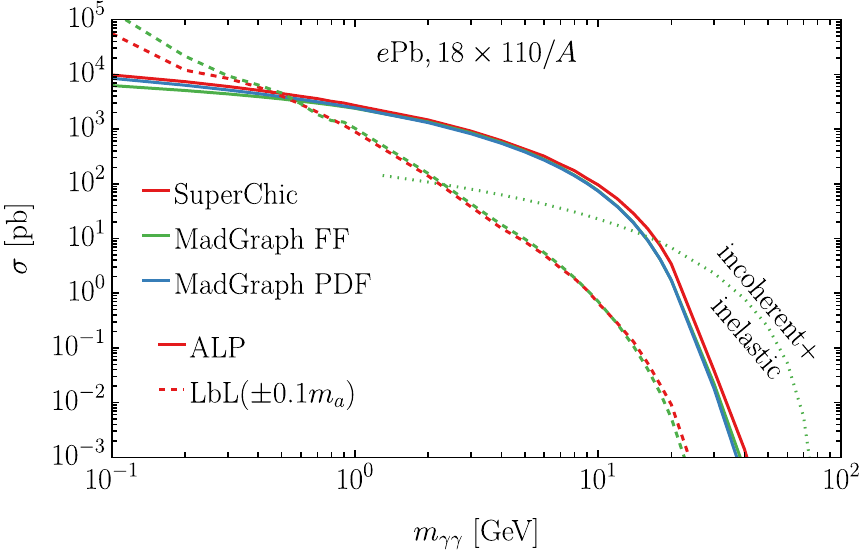}
\includegraphics[width=0.49\textwidth]{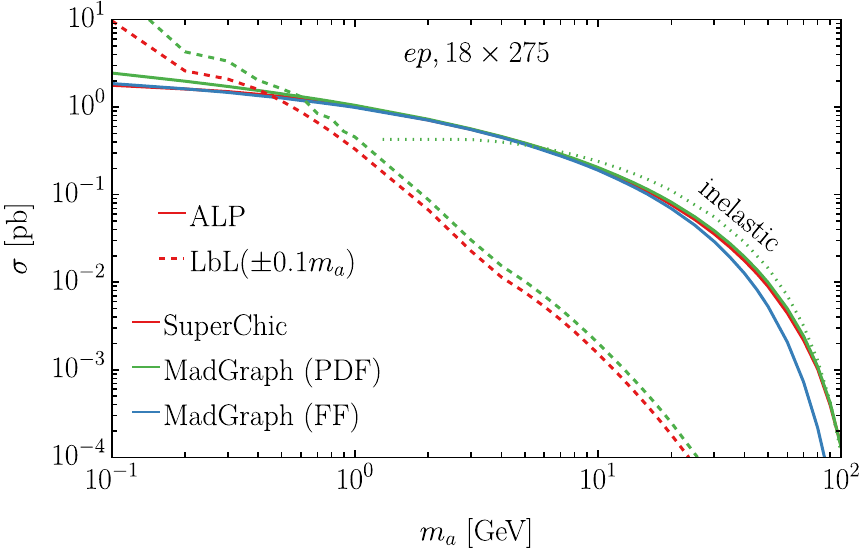}
\caption{Cross sections for  ALP production and light-by-light scattering in electron--ion (left) and electron--proton (right) collisions, calculated with \texttt{SuperChic}, \texttt{MadGraph} Form Factor (FF), and \texttt{MadGraph} PDF approaches. In addition, we also present the ALP production through proton DIS scattering and the sum of the ion DIS and incoherent scattering. Here we fix the ALP-photon coupling $g_{a\gamma\gamma}=1/(4\Lambda)$ with $\Lambda=1~\TeV$.
}
\label{fig:SC2MG}
\end{figure}

As an application of the collinear coherent photon PDF, we show the cross sections for ALP production and LbL scattering in Fig.~\ref{fig:SC2MG} (left). 
The lead ion photon PDF $f_{\gamma/\rm Pb}$  is implemented in the LHAPDF format~\cite{Buckley:2014ana} and directly fed into \texttt{MadGraph}. 
We then calculate $\gamma_{\rm Pb}\gamma_e\to\gamma\gamma$,
with $f_{\gamma/e}$   implemented using the improved Weizs\"acker-Williams approximation~\cite{Frixione:1993yw}.
As a benchmark, we compare three implementations: (i) the full form factor calculation in \texttt{SuperChic}, which retains the complete $2\to4$ kinematics for $eA\to eA\gamma\gamma$; (ii) an independent \texttt{MadGraph} calculation using a full form factor treatment; and (iii) a collinear photon PDF treatment in \texttt{MadGraph} with a nuclear photon PDF constructed using the \texttt{ALPtraum} form factor. 
For the LbL process, we impose the invariant mass window selection  $0.9 \, m_a < m_{\gamma\gamma} < 1.1 \, m_a$  to avoid the singularity in the $m_{\gamma\gamma}\to0$ limit. We see that the collinear PDF calculation agrees well with the full form factor results for both ALP production and LbL scattering. In the LbL case, the PDF approach yields a slightly larger cross section. This difference arises from the massless fermion approximation used in the \texttt{MadGraph} loop calculation, whereas \texttt{SuperChic} properly accounts for the relevant fermion mass threshold effects.

In Fig.~\ref{fig:SC2MG} (right), we present a similar comparison 
between a full form factor calculation and a photon PDF approach for ALP production and LbL scattering in electron--proton collisions. 
The elastic photon PDF in this case is well determined by various PDF groups~\cite{Xie:2021equ,Harland-Lang:2019pla,Cridge:2021pxm,Bertone:2017bme,NNPDF:2024djq}. 
As in the ion case discussed above, we find reasonable agreement between the different approaches for the case of electron--proton collisions.

\begin{figure}
    \centering
    \includegraphics[width=0.49\linewidth]{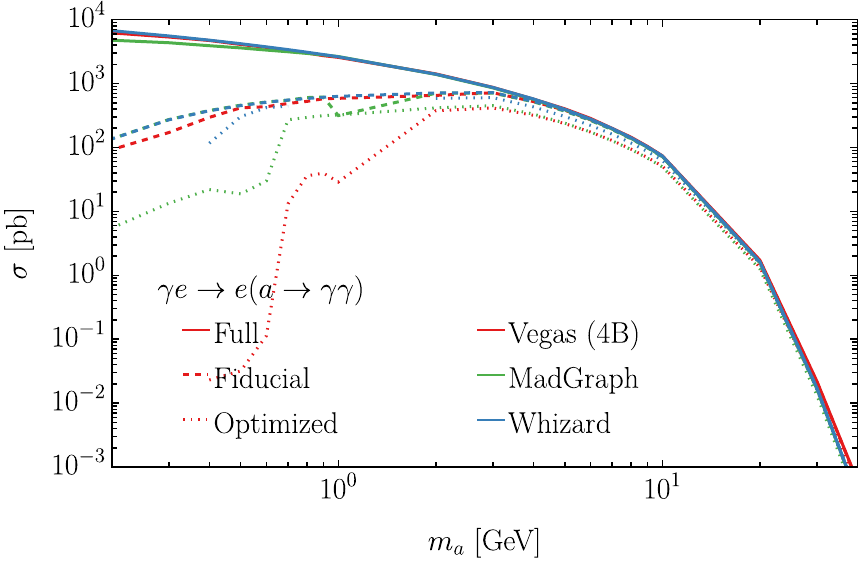}    
    \includegraphics[width=0.49\linewidth]{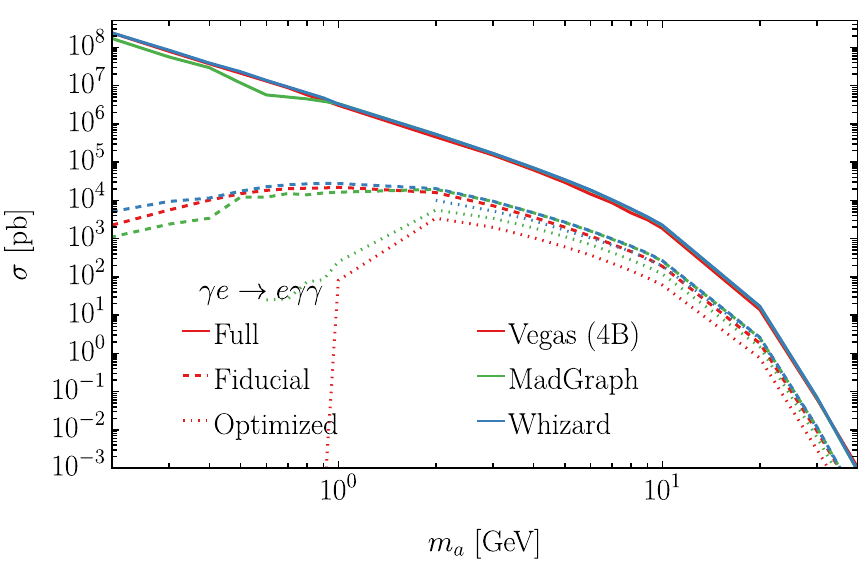}
    \caption{Cross sections as a function of ALP mass using the nuclear coherent photon PDF for the ALP production (left) and double bremsstrahlung background (right). The fiducial and optimized four-body double bremsstrahlung curves use the photon separation given in App.~\ref{app:MC4FF}. Here we fix the ALP-photon coupling $g_{a\gamma\gamma}=1/(4\Lambda)$ with $\Lambda=1~\TeV$.}
    \label{fig:PDF3B}
\end{figure}

For the two photon-initiated processes of ALP production and LbL scattering, both incoming photons can be treated within the collinear approximation. 
By contrast, the double bremsstrahlung background can be modeled using a single collinear photon through the process $\gamma_{\rm Pb}e\to e\gamma\gamma$.
The same single collinear photon treatment can also be applied to ALP production.
In Fig.~\ref{fig:PDF3B}, we present the one collinear photon approximation for both ALP production and double bremsstrahlung. 
The figure compares the single collinear photon approximation with the full four-body \texttt{Vegas} result. The fiducial and optimized double bremsstrahlung comparisons also depend on the separation cuts described in App.~\ref{app:MC4FF}.
With additional optimized cuts in Eq.~(\ref{eq:opt}) applied, the collinear approximation begins to fail in the low ALP mass region (typically $m_a\lesssim1~\GeV$).

The coherent photon PDF grids are tabulated in the LHAPDF6 format~\cite{Buckley:2014ana}, which are available in the \href{https://github.com/kepingxie/MC4FFs}{GitHub} repository~\cite{GitHub}. 
The default central set is constructed using the \texttt{ALPtraum} form factor, while alternative choices from \texttt{STARlight} and \texttt{TridentSmite} are taken as the Hessian symmetric error sets.
In addition, the inelastic and incoherent photon sets are also provided in terms of the nuclear PDF convention in Eq.~(\ref{eq:nPDF}).
These can be interfaced with general-purpose event generators, including \texttt{MadGraph}~\cite{Alwall:2014hca,Frederix:2018nkq}, \texttt{Whizard}~\cite{Kilian:2007gr,Moretti:2001zz,Christensen:2010wz}, \texttt{Sherpa}~\cite{Sherpa:2024mfk}, and \texttt{Herwig}~\cite{Bewick:2023tfi} for phenomenological simulations.

\bibliographystyle{utphys}
\bibliography{ref}
\end{document}